\documentclass[12pt]{article}
\usepackage{amsmath}
\usepackage[round]{natbib}
\usepackage{amssymb,xcolor}
\usepackage{appendix}
\usepackage{amsthm}
\usepackage{hyperref}
\usepackage{enumitem}
\usepackage{dsfont}
\usepackage{mathtools} 
\mathtoolsset{showonlyrefs=true} 

\usepackage{caption}
\usepackage{kotex}
\usepackage[margin=0.7in]{geometry}

\numberwithin{equation}{section}
\usepackage{comment}

\usepackage{titling}
\newtheorem{thm}{Theorem}[section]

\newtheorem{defi}{Definition}[section]
\newtheorem{assume}{Assumption}[section]

\newtheorem{lemma}[thm]{Lemma}

\newtheorem{remark}{Remark}[section]

\begin{document}
\author{
Jaehyun Kim\thanks{jaehyunkim@cuhk.edu.hk}
\quad\textnormal{and}\quad
Hoi Ying Wong\thanks{hywong@cuhk.edu.hk}
\\[1.5ex]
\normalsize Department of Statistics and Data Science
\\
\normalsize The Chinese University of Hong Kong
\\
\normalsize Shatin, N.T., Hong Kong
}

\title{Robust Stochastic Optimization in Diffusion Markets}

\maketitle	

\begin{abstract}
We develop a unified framework for solving a broad class of robust stochastic optimization problems in diffusion markets with nondominated model uncertainty. The framework accommodates regular and singular controls, stopping decisions, and path-dependent objectives and constraints. We characterize the robust value and identify a saddle point consisting of an optimal strategy and a worst-case law. A common strategy construction allows the method to accommodate different objectives, control structures, and pathwise admissibility requirements under suitable conditions. The required aggregation is established under either the Continuum Hypothesis or a c\`adl\`ag volatility assumption. We apply the framework to robust consumption and investment with shortfall aversion, with and without discounting.
\end{abstract}

\section{Introduction}

Dynamic decisions often have to be made without a uniquely specified probability law for the underlying state. A strategy that is optimal under one model may perform poorly under another or fail to satisfy the relevant constraints. Robust optimization addresses this uncertainty by evaluating decisions over a family of plausible laws. Its purpose is to select strategies whose feasibility and worst-case performance can be justified without identifying the true model. This is particularly relevant when present decisions create future commitments or when constraints depend on the history of the system.

This paper develops a unified method for a broad class of robust stochastic optimization problems in diffusion markets with nondominated model uncertainty. The formulation accommodates regular and singular controls, stopping decisions, and path-dependent objectives and constraints. Under suitable structural conditions, we characterize the robust value and identify a saddle point consisting of an optimal strategy and a worst-case law. A central feature is that the same construction can be adapted to different objectives, control structures, and admissibility requirements.

Robust stochastic optimization has been studied through nonlinear partial differential equations and second-order backward stochastic differential equations. In Markovian diffusion models, robust terminal-wealth optimization under drift and volatility uncertainty is analyzed through Hamilton--Jacobi--Bellman--Isaacs equations for power and exponential utilities \cite{tevzadze2013robust}. Under nondominated volatility uncertainty, second-order BSDEs characterize values and optimal strategies for exponential, power, and logarithmic utilities \cite{matoussi2015robust}. In these approaches, the objective and control constraints enter the associated equation or generator, and their analysis must be accompanied by verification of the candidate strategy's admissibility and optimality.

Other work exploits the structure of utility functions or convex duality. For logarithmic and power utility, optimal constant-proportion portfolios are obtained within a class of semimartingale laws with uncertain characteristics, and a worst-case L\'evy law and a saddle point are identified under additional compactness assumptions \cite{neufeld2018robust}. A duality theory for robust terminal-wealth utility maximization is established through a bipolar relation between terminal claims and dual variables \cite{bartl2021duality}.

Robust stopping and singular-control problems have also been investigated. Nonlinear Snell envelopes yield optimal stopping rules and a game value in a non-Markovian setting, together with a saddle point under a compactness condition \cite{nutz2015optimal}. For irreversible consumption with adjustment costs, robust singular control is connected to optimal $G$-stopping through duality, reflected $G$-BSDEs, and free-boundary analysis \cite{park2025irreversible}.

The difficulty addressed here is to construct a common strategy and verify its admissibility and performance throughout the uncertainty class. Solutions obtained separately under individual laws do not automatically provide such a strategy. In a nondominated setting, stochastic integrals constructed under different laws are defined only up to law-dependent null sets. Passing from these separate constructions to a common process requires an aggregation argument \cite{soner2011quasi,nutz2012pathwise}. We combine stochastic integral aggregation with pathwise arguments to construct a strategy that is admissible under every candidate law and optimal for the robust problem. The scope of this method extends beyond the particular admissible class considered here. Under suitable conditions, the same construction accommodates different objectives, control structures, and admissibility requirements, providing a unified approach to a broader range of robust optimization problems; see Remark~\ref{rmk:useful}.

We apply the framework to robust consumption and investment with shortfall aversion. Using the auxiliary solutions in \cite{kim2026duality}, we obtain the robust value and optimal strategy with and without discounting. This application shows that the required conditions on the auxiliary solution and the objective are satisfied for a class of path-dependent preferences, even when current consumption affects future reference levels and admissibility constraints.

The paper is organized as follows. Section~\ref{sec:pre} introduces the market framework, the uncertainty class, and the admissibility conditions. Section~\ref{sec:main} develops the common strategy construction and proves the main results. Section~\ref{sec:app} presents the application to shortfall aversion. Section~\ref{sec:conclusion} concludes the paper.

\section{Preliminaries and Problem Formulation}\label{sec:pre}

We consider a financial market consisting of one risk-free asset $S^0=(S_t^0)_{t\ge0}$ with constant interest rate $r>0$ and $d$ risky assets with price process $S=(S_t)_{t\ge0}$, where $S_t=(S_t^1,\ldots,S_t^d)^\top\in(0,\infty)^d$.
For a fixed initial price vector $s_0\in(0,\infty)^d$, we work on the canonical space $\Omega=\{\omega\in C([0,\infty);(0,\infty)^d):\omega(0)=s_0\}$, consisting of all continuous paths from $[0,\infty)$ to $(0,\infty)^d$ starting at $s_0$. The canonical process $S$ is defined by $S_t(\omega)=\omega(t)$.

The right-continuous canonical filtration is $\mathbb F=(\mathcal F_t)_{t\ge0}$, where $\mathcal F_t:=\bigcap_{u>t}\sigma(S_s:0\le s\le u)$, and we set $\mathcal F:=\sigma(\bigcup_{t\ge0}\mathcal F_t)$.
We write $\mathbb S^d$ for the space of real symmetric $d\times d$ matrices, and $\mathbb S_+^d$ and $\mathbb S_{++}^d$ for its subsets of positive semidefinite and positive definite matrices, respectively. For $A,B\in\mathbb S^d$, the notation $A\succeq B$ means that $A-B\in\mathbb S_+^d$. We use $|\cdot|$ for the Euclidean norm of vectors and write $\mathbf1_d=(1,\ldots,1)^\top\in\mathbb R^d$.

\begin{assume}\label{ass:uncertainty}
The set $\Theta\subset\mathbb R^d\times\mathbb S_{++}^d$ is nonempty, compact, and convex. Moreover, $\mu_i>r$ for every $i=1,\ldots,d$ and every $(\mu,\sigma)\in\Theta$.
\end{assume}
Since $\Theta$ is compact and $\Theta\subset\mathbb R^d\times\mathbb S_{++}^d$, the smallest eigenvalue of $\sigma$ is a continuous, strictly positive function on $\Theta$ and therefore has a strictly positive minimum. Consequently, there exists $\underline\sigma\in\mathbb S_{++}^d$ such that $\sigma\succeq\underline\sigma$ for every $(\mu,\sigma)\in\Theta$.
The map $(\mu,\sigma)\mapsto|\sigma^{-1}(\mu-r\mathbf1_d)|$
is continuous and strictly positive on the compact set $\Theta$.
Let $(\mu^*,\sigma^*)\in\Theta$ be a minimizer, so that
\begin{align}\label{eqn:1-3}
 \big|(\sigma^*)^{-1}(\mu^*-r\mathbf1_d)\big|
 =\min_{(\mu,\sigma)\in\Theta}
 \big|\sigma^{-1}(\mu-r\mathbf1_d)\big|>0.
\end{align}

We next introduce the probability laws associated with $\Theta$. To specify the filtration used under each law, we first define its completion.
For each probability law $P$ on $(\Omega,\mathcal F)$, denote by $\mathcal N^P$ the collection of all subsets of $\mathcal F$-measurable $P$-null sets. Define $\mathcal F^P:=\mathcal F\vee\mathcal N^P$ and $\mathcal F_t^P:=\mathcal F_t\vee\mathcal N^P$ for $t\ge0$. Since $\mathbb F$ is right-continuous, $\mathbb F^P:=(\mathcal F_t^P)_{t\ge0}$ is its usual $P$-augmentation. We use the same symbol $P$ for its extension to $\mathcal F^P$.

\begin{defi}
The class $\mathcal P_\Theta$ consists of all probability laws $P$ on $(\Omega,\mathcal F)$ for which there exist a $d$-dimensional $P$-Brownian motion $W^P$ with respect to $\mathbb F^P$ and an $\mathbb F^P$-progressively measurable coefficient process $(\mu^P,\sigma^P)$ such that the canonical process $S$ satisfies
\begin{align}
 dS_t=\operatorname{Diag}(S_t)\bigl(\mu_t^P\,dt+\sigma_t^P\,dW_t^P\bigr),
 \qquad S_0=s_0,
\end{align}
and
\begin{align*}
 (\mu_t^P,\sigma_t^P)\in\Theta
 \qquad dt\otimes P\text{-almost everywhere}.
\end{align*}
Here $\operatorname{Diag}(S_t)$ denotes the diagonal matrix with diagonal entries $S_t^1,\ldots,S_t^d$.
\end{defi}

The class $\mathcal P_\Theta$ is nonempty. Indeed, fix a constant pair $(\bar\mu,\bar\sigma)\in\Theta$. On $D=(0,\infty)^d$, the drift and covariance coefficients are smooth, and the covariance matrix is positive definite. By \cite[Chapter~1, Theorems~7.6, 12.1, and~13.1]{pinsky1995positive}, with localization, there exist a probability law $\bar P$ on $(\Omega,\mathcal F)$ and a $d$-dimensional $\bar P$-Brownian motion $W^{\bar P}$ with respect to $\mathbb F^{\bar P}$ such that
\begin{align}\label{eqn:1-2}
 dS_t=\operatorname{Diag}(S_t)\bigl(\bar\mu\,dt+\bar\sigma\,dW_t^{\bar P}\bigr),
 \qquad S_0=s_0.
\end{align}
Since $(\bar\mu,\bar\sigma)\in\Theta$, it follows that
\begin{align*}
 \bar P\in\mathcal P_\Theta,
 \qquad \mathcal P_\Theta\ne\varnothing.
\end{align*}

The family $\mathcal P_\Theta$ represents uncertainty about the drift and volatility of stock prices; see \cite{denis2013optimal}, \cite{neufeld2014measurability}, \cite{neufeld2018robust,bartl2021duality}, \cite{park2023robust}, \cite{park2025irreversible}
for related formulations.
The probability measures in $\mathcal P_\Theta$ are not necessarily dominated by a common probability measure.

Using the filtrations $\mathbb F^P$, $P\in\mathcal P_\Theta$, we introduce the filtration
\begin{align}\label{eqn:1-17}
 \mathcal G_t:=\bigcap_{P\in\mathcal P_\Theta}\mathcal F_t^P,
 \qquad \mathbb G:=(\mathcal G_t)_{t\ge0}.
\end{align}
We denote by $\mathcal C_+$ the space of continuous functions $z:[0,\infty)\to(0,\infty)$ and, for each integer $m\ge1$, by $\mathcal D^m$ the space of c\`adl\`ag functions $\eta:[0,\infty)\to\mathbb R^m$, with $\mathcal D:=\mathcal D^1$. These spaces are equipped with the Borel $\sigma$-algebras generated by their canonical processes.

For a path $\eta$ and $t\ge0$, let $\eta^t(s):=\eta(s\wedge t)$ for $s\ge0$. A functional $F$ is called nonanticipating if
\begin{align*}
 F(t,\eta_1,\ldots,\eta_k)
 =F(t,\eta_1^t,\ldots,\eta_k^t)
\end{align*}
for all $t\ge0$ and $\eta_1,\ldots,\eta_k\in \mathcal{D}$.
The portfolio process $\pi=(\pi_t)_{t\ge0}$ specifies the amounts invested in the $d$ risky assets, $c=(c_t)_{t\ge0}$ is the nonnegative consumption rate, and $\Upsilon=(\Upsilon_t)_{t\ge0}$ is an additional $\mathbb R^m$-valued control. Stopping times can also be included as additional controls by setting $\Upsilon_t=(\mathbf1_{\{\tau_1\le t\}},\ldots,\mathbf1_{\{\tau_m\le t\}})$, where $\tau_1,\ldots,\tau_m$ are $\mathbb G$-stopping times.  This process is $\mathbb G$-adapted and c\`adl\`ag.  For initial wealth $x\in\mathbb R$, let $\mathfrak K:[0,\infty)\times\mathcal D\times \mathcal D^m\to\mathbb R$ be a jointly Borel measurable, nonanticipating functional. The wealth process $X^{P,c,\pi,\Upsilon}$ under $P$ is defined by
\begin{align}\label{eqn:1-18}
 \begin{aligned}
 dX_t^{P,c,\pi,\Upsilon}
 &=\bigl(rX_t^{P,c,\pi,\Upsilon}-c_t+\pi_t^\top(\mu_t^P-r\mathbf1_d)\bigr)\,dt+\pi_t^\top\sigma_t^P\,dW_t^P+dK_t^{c,\Upsilon},\\
 X_{0-}^{P,c,\pi,\Upsilon}&=x,\qquad K_{0-}^{c,\Upsilon}=0.
 \end{aligned}
\end{align}
Here $K_t^{c,\Upsilon}:=\mathfrak K\bigl(t,(c_s)_{0\le s\le t},(\Upsilon_s)_{0\le s\le t}\bigr)$. The jump at time zero is included, so that $X_0^{P,c,\pi,\Upsilon}=x+K_0^{c,\Upsilon}$.

For $h>0$, the habit process $H^{h,c}=(H_t^{h,c})_{t\ge0}$ is defined by
\begin{align*}
 H_t^{h,c}:=h\vee\sup_{0\le s\le t}c_s.
\end{align*}
Let $\ell:(0,\infty)\to\mathbb R$ be Borel measurable and $b:[0,\infty)\times\mathcal D\times\mathcal D\times\mathcal D^m\to\mathbb R$ be jointly Borel measurable and nonanticipating. For $x\in\mathbb R$ and $h>0$, denote by $\mathcal A(x,h;\mathcal P_\Theta)$ the set of all triples $(c,\pi,\Upsilon)$ with values in $[0,\infty)\times\mathbb R^d\times\mathbb R^m$ satisfying the following conditions for every $P\in\mathcal P_\Theta$, with all pathwise conditions understood $P$-almost surely
\begin{enumerate}[label=(\roman*)]
\item
The processes $c,\pi,\Upsilon$ are $\mathbb G$-progressively measurable, and
\begin{align*}
 \int_0^T\bigl(c_t+|\pi_t|^2\bigr)\,dt<\infty,
\end{align*}
for every $T>0$.

\item
The processes $c,\Upsilon,K^{c,\Upsilon}$ have c\`adl\`ag paths, and $K^{c,\Upsilon}$ has locally finite variation. Moreover,
\begin{align*}
 c_t\ge\ell(H_t^{h,c})
 \quad\text{for every }t\ge0.
\end{align*}

\item
The wealth process satisfies
\begin{align}\label{eqn:1-19}
 \begin{aligned}
 X_t^{P,c,\pi,\Upsilon}
 &\ge b\bigl(t,(c_s)_{0\le s\le t},(H_s^{h,c})_{0\le s\le t},(\Upsilon_s)_{0\le s\le t}\bigr),\\
 &\hspace{20mm}\text{for every }t\ge0.
 \end{aligned}
\end{align}
\end{enumerate}
The admissibility conditions may be modified to accommodate different models. We discuss corresponding extensions of our results in Remark~\ref{rmk:useful}.
For $(c,\pi,\Upsilon)\in\mathcal A(x,h;\mathcal P_\Theta)$ and $P\in\mathcal P_\Theta$, define
\begin{align}\label{eqn:1-20}
 J(x,h;c,\pi,\Upsilon,P)
 :=\mathbb E^P\!\left[
 U\bigl((c_t)_{t\ge0},(H_t^{h,c})_{t\ge0},(\Upsilon_t)_{t\ge0},
        (X_t^{P,c,\pi,\Upsilon})_{t\ge0}\bigr)\right],
\end{align}
where $U:\mathcal D\times\mathcal D\times\mathcal D^m\times\mathcal D
\to[-\infty,\infty]$ is a Borel measurable functional. If the expectations of its positive and negative parts are both infinite, we set $J(x,h;c,\pi,\Upsilon,P):=-\infty$.

The robust value function is defined by
\begin{align*}
 v(x,h)
 :=\sup_{(c,\pi,\Upsilon)\in\mathcal A(x,h;\mathcal P_\Theta)}
    \inf_{P\in\mathcal P_\Theta}J(x,h;c,\pi,\Upsilon,P).
\end{align*}
We use the same notation for finite-horizon problems. For a finite horizon $T>0$, the functional $U$ depends only on the paths restricted to $[0,T]$, and the admissibility conditions are imposed on this interval.

\section{A General Robust Optimization Problem}\label{sec:main}

In this section, we solve the robust optimization problem under the assumptions stated below.

Let $P^*\in\mathcal P_\Theta$ be the probability law associated with the constant coefficients $(\mu^*,\sigma^*)$ chosen in \eqref{eqn:1-3}.  Under $P^*$, the canonical process $S$ satisfies
\begin{align*}
 dS_t=\operatorname{Diag}(S_t)\bigl(\mu^*\,dt+\sigma^*\,dW_t^{P^*}\bigr).
\end{align*}
The auxiliary value function is defined by
\begin{align}
 v^*(x,h)
 :=\sup_{(c,\pi,\Upsilon)\in\mathcal A(x,h;\{P^*\})}
 \mathbb E^{P^*}\!\left[
 U\bigl((c_t)_{t\ge0},(H_t^{h,c})_{t\ge0},(\Upsilon_t)_{t\ge0},
 (X_t^{P^*,c,\pi,\Upsilon})_{t\ge0}\bigr)\right],
\end{align}
with the convention $\sup\varnothing=-\infty$. Define its dual value function by
\begin{align*}
 \mathcal J(y,h):=\sup_{z>0}\bigl\{v^*(z,h)-zy\bigr\},
 \qquad y>0.
\end{align*}

\begin{assume}
\label{ass:upperbound}
For fixed $x,h>0$, the following conditions hold.
\begin{enumerate}[label=(\roman*)]
\item
The function $\mathcal J$ is finite and has a continuous derivative $\mathcal J_y$ on $(0,\infty)^2$. Moreover,
\[
 v^*(x,h)=\min_{y>0}\bigl\{\mathcal J(y,h)+xy\bigr\}\in\mathbb R.
\]
Let $y^*=y^*(x,h)>0$ be a minimizer. Then $x=-\mathcal J_y(y^*,h)$.

\item\label{eqn:ii}
There exists a deterministic Borel measurable function $f:[0,\infty)\times[0,\infty)\to\mathbb R$ with $f(t,0)=0$ for every $t\ge0$ such that, for every $T>0$, there exists $L_T<\infty$ satisfying
\[
 |f(t,y)-f(t,z)|\le L_T|y-z|,
 \qquad t\in[0,T],\quad y,z\ge0.
\]
Let $Y^*$ be the strictly positive, continuous, $\mathbb G$-progressively measurable solution under $P^*$ of
\begin{align}
 dY_t^*
 &=f(t,Y_t^*)\,dt-Y_t^*\bigl((\sigma^*)^{-1}(\mu^*-r\mathbf1_d)\bigr)^\top dW_t^{P^*},
 \qquad Y_0^*=y^*.\label{eqn:a-5}
\end{align}

\item
There exist jointly Borel measurable, nonanticipating functions $g:[0,\infty)\times(0,\infty)\times\mathcal C_+\to\mathbb R$, $\mathfrak S:[0,\infty)\times(0,\infty)\times\mathcal C_+\to\mathbb R^m$, and $\mathfrak C,\mathfrak X,\mathfrak P:[0,\infty)\times(0,\infty)\times\mathcal C_+\times\mathcal D\times\mathcal D^m\to\mathbb R$ such that
\begin{align*}
 (c^*,\pi^*,\Upsilon^*)
 &:=\Bigl(\mathfrak C\bigl(t,h,(Y_s^*)_{0\le s\le t},(H_s^*)_{0\le s\le t},(\Upsilon_s^*)_{0\le s\le t}\bigr),\\
 &\qquad\bigl(\sigma^*(\sigma^*)^\top\bigr)^{-1}(\mu^*-r\mathbf1_d)p_t^*,\quad
 \mathfrak S\bigl(t,h,(Y_s^*)_{0\le s\le t}\bigr)\Bigr)_{t\ge0}
 \in\mathcal A(x,h;\{P^*\}),
\end{align*}
where
\begin{align*}
 H_t^*&:=g\bigl(t,h,(Y_s^*)_{0\le s\le t}\bigr),\\
 p_t^*&:=\mathfrak P\bigl(t,h,(Y_s^*)_{0\le s\le t},(H_s^*)_{0\le s\le t},(\Upsilon_s^*)_{0\le s\le t}\bigr).
\end{align*}
The associated habit and wealth processes satisfy
\begin{align*}
 H_t^*&=H_t^{h,c^*}=h\vee\sup_{0\le s\le t}c_s^*,\\
 X_t^{P^*,c^*,\pi^*,\Upsilon^*}
 &=X_t^*:=\mathfrak X\bigl(t,h,(Y_s^*)_{0\le s\le t},(H_s^*)_{0\le s\le t},(\Upsilon_s^*)_{0\le s\le t}\bigr),\\
 &\hspace{12mm}\text{for every }t\ge0,\qquad P^*\text{-a.s.},
\end{align*}
where $X^{P^*,c^*,\pi^*,\Upsilon^*}$ is the wealth process defined by \eqref{eqn:1-18}. The process $p^*$ has c\`adl\`ag paths, $P^*$-almost surely.

\item
The triple $(c^*,\pi^*,\Upsilon^*)$ attains the auxiliary value:
\begin{align*}
 v^*(x,h)=\mathbb E^{P^*}\!\left[
 U\bigl((c_t^*)_{t\ge0},(H_t^{h,c^*})_{t\ge0},(\Upsilon_t^*)_{t\ge0},
 (X_t^{P^*,c^*,\pi^*,\Upsilon^*})_{t\ge0}\bigr)\right].
\end{align*}

\end{enumerate}
\end{assume}
When habit or an additional control is absent from the model, the corresponding variables and functional representations are omitted, and the associated conditions in the definition of admissibility and Assumption~\ref{ass:upperbound} are regarded as automatically satisfied.

Assumption~\ref{ass:upperbound} can often be verified directly from the auxiliary solutions obtained by the martingale and duality approach; see \cite{karatzas1987optimal}, \cite{cox1989optimal}, \cite{huang1992optimal}, \cite{kim2026duality}.
In particular, for $f(t,y)=(\rho-r)y$ with a constant $\rho\ge0$, the dual process satisfies
\begin{align}
    dY_t^*=(\rho-r)Y_t^*\,dt-Y_t^*\bigl((\sigma^*)^{-1}(\mu^*-r\mathbf1_d)\bigr)^\top dW_t^{P^*}.
\end{align}
Since $P^*\in\mathcal P_\Theta$, we have $\mathcal A(x,h;\mathcal P_\Theta)\subset\mathcal A(x,h;\{P^*\})$. Consequently,
\begin{align*}
 v(x,h)
 &=\sup_{(c,\pi,\Upsilon)\in\mathcal A(x,h;\mathcal P_\Theta)}\inf_{P\in\mathcal P_\Theta}J(x,h;c,\pi,\Upsilon,P)\\
 &\le\sup_{(c,\pi,\Upsilon)\in\mathcal A(x,h;\mathcal P_\Theta)}J(x,h;c,\pi,\Upsilon,P^*)\\
 &\le\sup_{(c,\pi,\Upsilon)\in\mathcal A(x,h;\{P^*\})}J(x,h;c,\pi,\Upsilon,P^*)=v^*(x,h).
\end{align*}
By Assumption~\ref{ass:upperbound}, this upper bound is finite.

Set $\kappa^*:=|(\sigma^*)^{-1}(\mu^*-r\mathbf1_d)|$, $b^*:=\mu^*-r\mathbf1_d$, and $a^*:=(\sigma^*)^2$. Define $\mathcal C:=\{\sigma^2:(\mu,\sigma)\in\Theta\}$ and, for $a\in\mathcal C$, set
\begin{align*}
 \mathcal B(a)&:=\{b\in\mathbb R^d:(r\mathbf1_d+b,a^{1/2})\in\Theta\},\qquad K(a):=a^{-1/2}\mathcal B(a),\\
 \mathcal D(a)&:=\left\{u\in\mathbb R^d:|u|\le1,\quad u^\top v\ge\kappa^*\text{ for every }v\in K(a)\right\}.
\end{align*}
The following lemmas will be used to construct a common strategy.

\begin{lemma}\label{lemma:conti_selction}
Suppose Assumption~\ref{ass:uncertainty} holds. Then there exists a continuous map $\beta:\mathcal C\to\mathbb R^d$ such that, for every $a\in\mathcal C$ and $b\in\mathcal B(a)$,
\begin{align}\label{eqn:2-7}
 \beta(a)^\top a\beta(a)&=(\kappa^*)^2,
 &\beta(a)^\top b&\ge (\kappa^*)^2.
\end{align}
The map $\beta$ is bounded on $\mathcal C$. Moreover,
\begin{align}\label{eqn:2-8}
 \beta(a^*)=(a^*)^{-1}b^*.
\end{align}
\end{lemma}

\begin{proof}
We first prove that $\mathcal D(a)$ is nonempty, compact, and convex. By definition, $\mathcal D(a)$ is compact and convex, so it remains to prove nonemptiness.  By the definition of $\mathcal C$ and the compactness and convexity of $\Theta$, the sets $\mathcal B(a)$ and $K(a)$ are nonempty, compact, and convex. We prove that
\begin{align*}
 \frac{p(a)}{|p(a)|}\in \mathcal D(a),
\end{align*}
where $p(a)=\operatorname*{arg\,min}_{v\in K(a)}|v|^2$.
For $p_1(a),p_2(a)\in K(a)$, we have
\begin{align*}
 \left|\frac{p_1(a)+p_2(a)}{2}\right|^2
 =\frac{|p_1(a)|^2+|p_2(a)|^2}{2}-\frac{|p_1(a)-p_2(a)|^2}{4}.
\end{align*}
Compactness of $K(a)$ ensures the existence of a minimizer $p(a)$. For $v\in K(a)$ and $0<t<1$, convexity gives $(1-t)p(a)+tv\in K(a)$. By minimality of $p(a)$, 
\begin{align}\label{eqn:a-1}
 \begin{aligned}
 0\le |(1-t)p(a)+tv|^2-|p(a)|^2&=2t\,p(a)^\top(v-p(a))+t^2|v-p(a)|^2\\
 &=t\bigl(|v|^2-|p(a)|^2\bigr)-t(1-t)|v-p(a)|^2.
 \end{aligned}
\end{align}
If $v$ is another minimizer, then \eqref{eqn:a-1} implies $v=p(a)$. Thus $p(a)$ is unique. For arbitrary $v\in K(a)$, dividing \eqref{eqn:a-1} by $t>0$ and letting $t\downarrow0$ yields $p(a)^\top(v-p(a))\ge0$.
Moreover, \eqref{eqn:1-3} gives $|p(a)|\ge\kappa^*>0$. Therefore,
\begin{align}\label{eqn:1-10}
 \frac{p(a)^\top}{|p(a)|}v\ge|p(a)|\ge\kappa^*,
 \qquad v\in K(a).
\end{align}
Since $\left|\frac{p(a)}{|p(a)|}\right|=1$, we have $\frac{p(a)}{|p(a)|}\in\mathcal D(a)$. Hence $\mathcal D(a)$ is nonempty.

 We next prove that there exists a continuous function $u:\mathcal C\to\mathbb R^d$ such that
\begin{align}\label{eqn:1-4}
 u(a)\in\mathcal D(a),\qquad a\in\mathcal C.
\end{align}
Let $2^{\mathbb R^d}$ denote the collection of all subsets of $\mathbb R^d$, and define the set-valued mapping $\varphi:\mathcal C\to2^{\mathbb R^d}$ by $\varphi(a):=\mathcal D(a)$.
Since $\mathcal C$ is a compact metric space and each $\mathcal D(a)$ is nonempty, closed, and convex, it suffices, by \cite[Theorem A]{michael1959convex}, to verify that
\begin{align}\label{eqn:1-5}
 \{a\in\mathcal C:\varphi(a)\cap O\ne\varnothing\}
 \quad\text{is open in }\mathcal C
\end{align}
for every open set $O\subseteq\mathbb R^d$.

We now prove \eqref{eqn:1-5}. Fix a sequence $(a_n)$ in $\mathcal C$ converging to $a_0\in\mathcal C$. We first show that, for every $u_0\in\mathcal D(a_0)$,
\begin{align}\label{eqn:1-9}
 \begin{aligned}
 \lim_{n\to\infty}\max_{v\in K(a_n)}\operatorname{dist}(v,K(a_0))=0,\quad \lim_{n\to\infty}\max_{v\in K(a_n)}(\kappa^*-u_0^\top v)^+=0.
 \end{aligned}
\end{align}
Suppose, to the contrary, that $\max_{v\in K(a_n)}\operatorname{dist}(v,K(a_0))\not\to0$ as $n\to\infty$. Then there exist $\varepsilon>0$, a subsequence relabelled as $(a_n)$, and points $v_n\in K(a_n)$ such that
\begin{align}\label{eqn:1-8}
 \operatorname{dist}(v_n,K(a_0))\ge\varepsilon,
 \qquad n\in\mathbb N.
\end{align} 
By the definition of $K(a_n)$,
\begin{align}\label{eqn:1-6}
 v_n=a_n^{-1/2}b_n,
\end{align}
for some $(r\mathbf1_d+b_n,a_n^{1/2})\in\Theta$. By compactness of $\Theta$, the sequence $(v_n)$ is bounded. Thus there exists a subsequence $(v_{n_k})$ converging to some $v_0\in\mathbb R^d$.
 By \eqref{eqn:1-6}, we have
$(r\mathbf1_d+a_{n_k}^{1/2}v_{n_k},a_{n_k}^{1/2})\in\Theta$ and

\begin{align*}
 (r\mathbf1_d+a_0^{1/2}v_0,a_0^{1/2})\in\Theta.
\end{align*}
It gives $v_0\in K(a_0)$, so $\operatorname{dist}(v_{n_k},K(a_0))\le|v_{n_k}-v_0|\to0$, contradicting \eqref{eqn:1-8}.
Next, for any $v_n\in K(a_n)$, choose $w_n\in K(a_0)$ such that
\begin{align}\label{eqn:1-11}
 |v_n-w_n|=\operatorname{dist}(v_n,K(a_0)).
\end{align}
Since $u_0^\top w_n\ge\kappa^*$ and $|u_0|\le1$, we have $\kappa^*-u_0^\top v_n\le u_0^\top(w_n-v_n)\le|w_n-v_n|$.
Taking positive parts, maximizing over $v_n\in K(a_n)$, and letting $n\to\infty$, we obtain
\begin{align*}
 0\le\lim_{n\to\infty}\max_{v\in K(a_n)}(\kappa^*-u_0^\top v)^+
 \le\lim_{n\to\infty}\max_{v\in K(a_n)}
       \operatorname{dist}(v,K(a_0))=0.
\end{align*}
 We next prove that, for every $u_0\in\mathcal D(a_0)$, there exist $u_n\in\mathcal D(a_n)$ such that
\begin{align}\label{eqn:1-16}
 \lim_{n\to\infty}u_n=u_0.
\end{align} 
Let
\begin{align}\label{eqn:1-12}
 \eta_n=\max_{v\in K(a_n)}\operatorname{dist}(v,K(a_0)),\qquad
 \epsilon_n=\max_{v\in K(a_n)}(\kappa^*-u_0^\top v)^+.
\end{align}
First, suppose that $|p(a_0)|>\kappa^*$. Define
\begin{align*}
 \delta_n=\frac{\epsilon_n}{\frac{|p(a_0)|-\kappa^*}{2}+\epsilon_n},\qquad
 u_n=(1-\delta_n)u_0+\delta_n\frac{p(a_0)}{|p(a_0)|}.
\end{align*}
For $v_n\in K(a_n)$, choose $w_n$ satisfying \eqref{eqn:1-11}. By \eqref{eqn:1-10} and \eqref{eqn:1-12}, we have
\begin{align*}
 \left(\frac{p(a_0)}{|p(a_0)|}\right)^\top v_n
 \ge\left(\frac{p(a_0)}{|p(a_0)|}\right)^\top w_n-|v_n-w_n|
 \ge|p(a_0)|-\eta_n.
\end{align*}
By \eqref{eqn:1-9}, there exists $N$ such that, for every $n\ge N$ and $v_n\in K(a_n)$,
\begin{align}\label{eqn:1-13}
 \left(\frac{p(a_0)}{|p(a_0)|}\right)^\top v_n
 \ge\kappa^*+\frac{|p(a_0)|-\kappa^*}{2}.
\end{align}
By the definition of $\epsilon_n$, for every $v_n\in K(a_n)$,
\begin{align}\label{eqn:2-2}
 u_0^\top v_n\ge\kappa^*-\epsilon_n.
\end{align}
Combining \eqref{eqn:1-13} and \eqref{eqn:2-2}, we obtain, for $n\ge N$ and $v_n\in K(a_n)$,
\begin{align*}
 u_n^\top v_n\ge(1-\delta_n)(\kappa^*-\epsilon_n)
 +\delta_n\left(\kappa^*+\frac{|p(a_0)|-\kappa^*}{2}\right)\ge\kappa^*.
\end{align*} Since $0\le\delta_n\le1$ and $\delta_n\to0$, we have $|u_n|\le1$ and $u_n\to u_0$. Thus $u_n\in\mathcal D(a_n)$ for $n\ge N$.
For $n<N$, choose any $u_n\in\mathcal D(a_n)$. This proves \eqref{eqn:1-16} when $|p(a_0)|>\kappa^*$. Next, suppose that $|p(a_0)|=\kappa^*$. Observe that, for every $u\in\mathcal D(a_0)$,
\begin{align*}
 \kappa^*\le u^\top p(a_0)\le|u||p(a_0)|\le\kappa^*.
\end{align*}
Then $|u|=1$ and $\frac{u^\top p(a_0)}{\kappa^*}=1$. Thus
\begin{align}\label{eqn:2-1}
 \left|u-\frac{p(a_0)}{\kappa^*}\right|^2
 =|u|^2+1-\frac{2u^\top p(a_0)}{\kappa^*}=0.
\end{align}
If $\epsilon_n=0$, then $u_0\in\mathcal D(a_n)$, and we set $u_n=u_0$. Otherwise, define
\begin{align}\label{eqn:2-4}
 \delta_n=\frac{\epsilon_n}{|p(a_n)|-\kappa^*+\epsilon_n},\qquad
 u_n=(1-\delta_n)u_0+\delta_n\frac{p(a_n)}{|p(a_n)|},
\end{align}
where $p(a_n)=\operatorname*{arg\,min}_{v\in K(a_n)}|v|^2$.
One can easily check that
\begin{align}\label{eqn:2-5}
 |u_n|\le1,\qquad |p(a_n)|\ge\kappa^*.
\end{align}
By \eqref{eqn:1-10} and \eqref{eqn:2-2}, for every $v_n\in K(a_n)$,
\begin{align}\label{eqn:2-3}
 u_0^\top v_n\ge\kappa^*-\epsilon_n,\qquad
 \frac{p(a_n)^\top v_n}{|p(a_n)|}\ge|p(a_n)|.
\end{align}
For $\epsilon_n>0$, this implies that
\begin{align*}
 u_n^\top v_n\ge(1-\delta_n)(\kappa^*-\epsilon_n)+\delta_n|p(a_n)|=\kappa^*.
\end{align*}
Thus $u_n\in\mathcal D(a_n)$.
By \eqref{eqn:2-1}, $u_0=\frac{p(a_0)}{\kappa^*}$ and $|u_0|=1$. For $\epsilon_n>0$, we have
\begin{align*}
 |u_n-u_0|^2
 &=\delta_n^2\left|\frac{p(a_n)}{|p(a_n)|}-u_0\right|^2
 =\delta_n^2\left(2-\frac{2u_0^\top p(a_n)}{|p(a_n)|}\right)\\
 &\le\frac{2\delta_n^2\bigl(|p(a_n)|-\kappa^*+\epsilon_n\bigr)}{|p(a_n)|}\\
 &=\frac{2\epsilon_n^2}{\bigl(|p(a_n)|-\kappa^*+\epsilon_n\bigr)|p(a_n)|}
 \le\frac{2\epsilon_n}{\kappa^*}.
\end{align*}
Here we used \eqref{eqn:2-4}, \eqref{eqn:2-3}, and \eqref{eqn:2-5}.
This proves \eqref{eqn:1-16}.
We now prove \eqref{eqn:1-5}. Suppose, to the contrary, that for some open set $O\subseteq\mathbb R^d$,
\begin{align*}
 \{a\in\mathcal C:\varphi(a)\cap O\ne\varnothing\}
 \quad\text{is not open in }\mathcal C.
\end{align*}
Then there exists $\bar a\in\mathcal C$ such that, for every $\varepsilon>0$,
\begin{align*}
 \begin{aligned}
 \bar a&\in\{a\in\mathcal C:\varphi(a)\cap O\ne\varnothing\},\\
 B(\bar a,\varepsilon)\cap\mathcal C
 &\not\subset\{a\in\mathcal C:\varphi(a)\cap O\ne\varnothing\}.
 \end{aligned}
\end{align*}
Let $\bar u\in\mathcal D(\bar a)\cap O$ and, for each $n\in\mathbb N$, let $a_n\in(B(\bar a,\frac{1}{n})\cap\mathcal C)\setminus\{a\in\mathcal C:\varphi(a)\cap O\ne\varnothing\}$. Then $a_n\to\bar a$. By \eqref{eqn:1-16}, there exists a sequence $u_n\in\mathcal D(a_n)$ such that $u_n\to\bar u$. Since $O$ is open and contains $\bar u$, we have $u_n\in O$ for all sufficiently large $n$. Thus $\mathcal D(a_n)\cap O\ne\varnothing$ for all sufficiently large $n$. This implies that $a_n\in\{a\in\mathcal C:\varphi(a)\cap O\ne\varnothing\}$ for such $n$. This contradicts the choice of $a_n$. Therefore, \eqref{eqn:1-5} holds. By Michael's theorem, there exists a continuous function $u:\mathcal C\to\mathbb R^d$ satisfying \eqref{eqn:1-4}.

 We next define $\beta:\mathcal C\to\mathbb R^d$ by
\begin{align}\label{eqn:2-12}
 \beta(a)=\kappa^*a^{-1/2}\frac{u(a)}{|u(a)|}.
\end{align}
For each $a\in\mathcal C$, compactness of $K(a)$ gives a constant $M_a>0$ such that 
\begin{align*}
 0<\kappa^*\le u(a)^\top v\le M_a|u(a)|,
 \qquad v\in K(a).
\end{align*}
Thus $|u(a)|\ge\frac{\kappa^*}{M_a}>0$, and $\beta$ is well defined by \eqref{eqn:2-12}. Continuity of $u$ and of $a\mapsto a^{-1/2}$ implies that $\beta$ is continuous. Since $\mathcal C$ is compact, $\beta$ is bounded.

 We finally prove \eqref{eqn:2-7} and \eqref{eqn:2-8}. The first identity in \eqref{eqn:2-7} follows directly from \eqref{eqn:2-12}. For every $b\in\mathcal B(a)$, we have
\begin{align*}
 a^{-1/2}b\in K(a),\qquad
 \beta(a)^\top b
 =\frac{\kappa^*}{|u(a)|}u(a)^\top a^{-1/2}b
 \ge\kappa^*u(a)^\top a^{-1/2}b.
\end{align*}
Since $u(a)\in\mathcal D(a)$, we have $|u(a)|\le1$ and $u(a)^\top a^{-1/2}b\ge\kappa^*>0$. Thus \eqref{eqn:2-7} holds. By \eqref{eqn:1-3} and uniqueness of the minimizer, we have
\begin{align*}
 p(a^*)=(\sigma^*)^{-1}(\mu^*-r\mathbf1_d),\qquad
 |p(a^*)|=\kappa^*.
\end{align*}
By \eqref{eqn:2-1}, $u(a^*)=\frac{p(a^*)}{\kappa^*}$ and $|u(a^*)|=1$. Since $(a^*)^{1/2}=\sigma^*$, we obtain
\begin{align*}
 \beta(a^*)
 =\kappa^*(a^*)^{-1/2}\frac{u(a^*)}{|u(a^*)|}
 =(a^*)^{-1}b^*.
\end{align*}
This completes the proof.
\end{proof}

\begin{lemma}
\label{lemma:aggregator}
Suppose Assumption~\ref{ass:uncertainty} holds. There exists a $\mathbb G$-predictable process $\widehat a$ taking values in $\mathcal C$ such that, for every $P\in\mathcal P_\Theta$,
\begin{align}\label{eqn:2-10}
 \widehat a_t=a_t^P
 \qquad dt\otimes P\text{-almost everywhere}.
\end{align}
\end{lemma}

\begin{proof}
We first introduce the space of continuous paths starting at zero and its canonical process.
\begin{align*}
 \Omega_0&:=\{\omega_0\in C([0,\infty);\mathbb R^d):\omega_0(0)=0\},\quad Z_t(\omega_0):=\omega_0(t),\\
 \mathcal F_t^Z&:=\bigcap_{u>t}\sigma(Z_s:0\le s\le u),\quad \mathcal F^Z:=\sigma\left(\bigcup_{t\ge0}\mathcal F_t^Z\right),
 \qquad \mathbb F^Z:=(\mathcal F_t^Z)_{t\ge0}.
\end{align*}
Define the bijection $\Psi$ by
\begin{align*}
 \Psi:\Omega\longrightarrow\Omega_0,\qquad
 (\Psi(\omega)(t))^i:=\log\left(\frac{\omega^i(t)}{s_0^i}\right),
 \qquad i=1,\ldots,d.
\end{align*}
For $P\in\mathcal P_\Theta$, define the probability measure $Q^P$ on $(\Omega_0,\mathcal F^Z)$ by
\begin{align*}
 Q^P(E)=P(\Psi^{-1}(E)),\qquad E\in\mathcal F^Z.
\end{align*}
As in \eqref{eqn:1-17}, define
\begin{align*}
 \mathcal G_t^Z:=\bigcap_{P\in\mathcal P_\Theta}
 (\mathcal F_t^Z\vee\mathcal N^{Q^P}),
 \qquad \mathbb G^Z:=(\mathcal G_t^Z)_{t\ge0},
\end{align*}
where $\mathcal N^{Q^P}$ denotes the collection of all subsets of $\mathcal F^Z$-measurable $Q^P$-null sets. We write $\mathcal F_t^{Z,Q^P}:=\mathcal F_t^Z\vee\mathcal N^{Q^P}$ and $\mathbb F^{Z,Q^P}:=(\mathcal F_t^{Z,Q^P})_{t\ge0}$.
Since $\Psi$ and its inverse are measurable and nonanticipating, and $Q^P=P\circ\Psi^{-1}$, we have $\Psi^{-1}(\mathcal G_t^Z)=\mathcal G_t$ for every $t\ge0$.

We next construct a $\mathbb G$-progressively measurable  process $\tilde a$ satisfying \eqref{eqn:2-10}. By It\^o's formula, for every $P\in\mathcal P_\Theta$,
\begin{align*}
 \log(S_t/s_0)
 =\int_0^t\left(\mu_s^P-\frac12\operatorname{diag}(a_s^P)\right)ds
 +\int_0^t\sigma_s^P\,dW_s^P.
\end{align*}
where $a_t^P:=\sigma_t^P(\sigma_t^P)^\top$ and $\operatorname{diag}(a):=(a_{11},\ldots,a_{dd})^\top$. Let $\gamma_t^P:=\mu_t^P-\frac12\operatorname{diag}(a_t^P)$. On $\Omega_0$, define
\begin{align*}
 \overline\gamma_t^P:=\gamma_t^P\circ\Psi^{-1},\quad \overline\sigma_t^P:=\sigma_t^P\circ\Psi^{-1},\quad
 \overline a_t^P:=a_t^P\circ\Psi^{-1},\quad
 \overline W_t^P:=W_t^P\circ\Psi^{-1}.
\end{align*}
For $0\le s<t$, $\lambda\in\mathbb R^d$, and $E\in\mathcal F_s^{Z,Q^P}$, we have
\begin{align*}
 \mathbb E^{Q^P}\!\left[\mathbf1_E
 e^{\mathrm i\lambda^\top(\overline W_t^P-\overline W_s^P)}\right]
 &=\mathbb E^P\!\left[\mathbf1_{\Psi^{-1}(E)}
 e^{\mathrm i\lambda^\top(W_t^P-W_s^P)}\right]\\
 &=Q^P(E)e^{-\frac12|\lambda|^2(t-s)}.
\end{align*}
Thus $\overline W^P$ is a $Q^P$-Brownian motion with respect to $\mathbb F^{Z,Q^P}$.
Since the It\^o integral is defined by approximation with simple processes, we have, for every $T>0$,
\begin{align*}
 \left(\int_0^T\sigma_s^P\,dW_s^P\right)
 \circ\Psi^{-1}
 =\int_0^T\overline\sigma_s^P\,d\overline W_s^P,
 \qquad Q^P\text{-a.s.}
\end{align*}
Consequently,
\begin{align*}
 dZ_t=\overline\gamma_t^P\,dt+\overline\sigma_t^P\,d\overline W_t^P
 \quad\text{under }Q^P.
\end{align*}
Since $\Theta$ is compact, $\overline\gamma^P$ and $\overline\sigma^P$ are bounded. By \cite[Corollary~12.1.5(iii)]{zhang2017backward}, for every $T>0$ there exists a $\mathbb G^Z$-progressively measurable process $\overline\sigma^{\,T}$ on $[0,T]$ such that

\begin{align*}
 \overline\sigma_t^{\,T}=\overline\sigma_t^P
 \qquad dt\otimes Q^P\text{-almost everywhere on }[0,T]\times\Omega_0,
 \qquad P\in\mathcal P_\Theta.
\end{align*}
Taking $T=n$, $n\in\mathbb N$, define
\begin{align*}
 \overline\sigma_0:=\sigma^*,\qquad
 \overline\sigma_t:=\overline\sigma_t^{\,n},
 \qquad n-1<t\le n.
\end{align*}
Then $\overline\sigma$ is $\mathbb G^Z$-progressively measurable and satisfies $\overline\sigma=\overline\sigma^P$, $dt\otimes Q^P$-almost everywhere, for every $P\in\mathcal P_\Theta$. 
Define
\begin{align*}
 \widetilde a_t(\omega):=
 \begin{cases}
 (\overline\sigma_t\overline\sigma_t^\top)(\Psi(\omega)),
 &\text{if }(\overline\sigma_t\overline\sigma_t^\top)(\Psi(\omega))\in\mathcal C,\\
 a^*,&\text{otherwise}.
 \end{cases}
\end{align*}
By construction and compactness of $\mathcal C$, $\widetilde a$ is bounded and $\mathbb G$-progressively measurable. Moreover,
\begin{align*}
 \widetilde a_t=a_t^P
 \qquad dt\otimes P\text{-almost everywhere},
 \qquad P\in\mathcal P_\Theta.
\end{align*}

Now we  construct a $\mathbb G$-predictable process satisfying \eqref{eqn:2-10}. Let
\begin{align*}
 A_t:=\int_0^t\widetilde a_s\,ds
 =\int_0^t a_s^P\,ds,
 \qquad t\ge0,\quad P\text{-a.s.}
\end{align*}
Since $A$ is continuous and $\mathbb G$-adapted, each process $t\mapsto n(A_t-A_{(t-\frac{1}{n})^+})$ is $\mathbb G$-predictable. Thus the process
\begin{align*}
 \widehat a_t:=
 \begin{cases}
 \displaystyle\lim_{n\to\infty}n\bigl(A_t-A_{(t-\frac{1}{n})^+}\bigr),
 &\text{if the limit exists and belongs to }\mathcal C,\\
 a^*,&\text{otherwise}
 \end{cases}
\end{align*}
is $\mathbb G$-predictable and takes values in $\mathcal C$. By the Lebesgue differentiation theorem, for every $P\in\mathcal P_\Theta$,
\begin{align*}
 \lim_{n\to\infty}n\bigl(A_t-A_{(t-\frac{1}{n})^+}\bigr)
 =\lim_{n\to\infty}n\int_{(t-\frac{1}{n})^+}^t a_s^P\,ds
 =a_t^P
 \qquad dt\otimes P\text{-almost everywhere}.
\end{align*}
Since $a_t^P\in\mathcal C$, $dt\otimes P$-almost everywhere, this proves \eqref{eqn:2-10}.
This completes the proof.
\end{proof}

 Define the process
 $q_t:=(q_t^1,\ldots,q_t^d)^\top=\beta(\widehat a_t)$, $t\ge0$. By Lemmas~\ref{lemma:conti_selction} and~\ref{lemma:aggregator}, $q$ is bounded and $\mathbb G$-predictable. Moreover, for every $P\in\mathcal P_\Theta$,
\begin{align*}
 q_t^\top a_t^Pq_t=(\kappa^*)^2,\qquad
 q_t^\top(\mu_t^P-r\mathbf1_d)\ge(\kappa^*)^2,
 \qquad dt\otimes P\text{-almost everywhere}.
\end{align*}

\begin{assume}\label{ass:CH}
We assume the Continuum Hypothesis.
\end{assume}

We now introduce the notion of a $\mathcal P_\Theta$-aggregator
and construct the common processes needed to define the robust strategy.
\begin{defi}
Let $\{X^P:P\in\mathcal P_\Theta\}$ be a family of processes such that, for every $P\in\mathcal P_\Theta$, $X^P$ is
$\mathbb F^P$-progressively measurable. A $\mathbb G$-progressively measurable process $X$ is called a $\mathcal P_\Theta$-aggregator of this family if
\begin{align*}
 X_t=X_t^P
 \quad\text{for all }t\ge0,\quad P\text{-a.s.},
 \qquad P\in\mathcal P_\Theta.
\end{align*}
Such an aggregator is called a c\`adl\`ag (respectively, continuous) $\mathcal P_\Theta$-aggregator if
\begin{align*}
 P\bigl(\{\omega:X_\cdot(\omega)
 \text{ is c\`adl\`ag (respectively, continuous)}\}\bigr)=1
 \qquad\text{for every }P\in\mathcal P_\Theta.
\end{align*}
\end{defi}
Since an aggregator coincides with $X^P$ for all $t\ge0$, $P$-almost surely, any $\mathcal P_\Theta$-aggregator is c\`adl\`ag (respectively, continuous) whenever each $X^P$ has c\`adl\`ag (respectively, continuous) paths $P$-almost surely.

\begin{lemma}\label{lemma:aggre_CH}
Suppose Assumptions~\ref{ass:CH} and~\ref{ass:uncertainty} hold. Then there exists a continuous $\mathcal P_\Theta$-aggregator $I$ such that, for every $P\in\mathcal P_\Theta$,
\begin{align}\label{eqn:2-13}
 I_t=\sum_{i=1}^d\int_0^t\frac{q_s^i}{S_s^i}\,dS_s^i
       -r\int_0^t q_s^\top\mathbf1_d\,ds,
 \qquad t\ge0,\quad P\text{-a.s.}
\end{align}
\end{lemma}

\begin{proof}
We first prove that, for each $P\in\mathcal P_\Theta$, the process
\begin{align}\label{eqn:2-14}
 I_t^P:=\sum_{i=1}^d\int_0^t\frac{q_s^i}{S_s^i}\,dS_s^i
       -r\int_0^t q_s^\top\mathbf1_d\,ds
\end{align}
is well defined and continuous. Since $q$ is $\mathbb G$-predictable and $S^i$ is strictly positive, continuous, and $\mathbb G$-adapted, $q^i/S^i$ is $\mathbb G$-predictable and hence $\mathbb F^P$-predictable. By Lemma~\ref{lemma:conti_selction} and compactness of
$\mathcal C\subset\mathbb S_{++}^d$, there exists a constant
$C>0$ such that
\begin{align}\label{eqn:2-11}
 (\kappa^*)^2=q_t^\top\widehat a_tq_t\ge C|q_t|^2,
 \qquad t\ge0.
\end{align}
By \eqref{eqn:2-11}, for every $T>0$ and $i=1,\ldots,d$, we have
\begin{align*}
 &\int_0^T\left|\frac{q_s^i}{S_s^i}\right|
           |S_s^i\mu_{i,s}^P|\,ds
 +\int_0^T\left(\frac{q_s^i}{S_s^i}\right)^2
           (S_s^i)^2\sum_{j=1}^d(\sigma_{ij,s}^P)^2\,ds\\
 &\qquad=\int_0^T\left(|q_s^i\mu_{i,s}^P|
                 +(q_s^i)^2(a_s^P)_{ii}\right)ds<\infty,
 \qquad P\text{-a.s.}
\end{align*}
 Thus, by \cite[Chapter~IV, Section~2, Corollary to Theorem~30]{protter2012stochastic}, each stochastic integral in \eqref{eqn:2-14} is well defined and continuous. 
 
 We next prove that the family $\{I^P:P\in\mathcal P_\Theta\}$
admits a $\mathcal P_\Theta$-aggregator. For each $P\in\mathcal P_\Theta$ and $i=1,\ldots,d$, let
\begin{align*}
 V_t^{P,i}:=\int_0^t S_s^i\mu_{i,s}^P\,ds,\qquad
 M_t^{P,i}:=\sum_{j=1}^d\int_0^t S_s^i\sigma_{ij,s}^P\,dW_s^{P,j}.
\end{align*}
Then $S^i=S_0^i+V^{P,i}+M^{P,i}$, and
\begin{align*}
 d\operatorname{Var}(V^{P,i})_t=|S_t^i\mu_{i,t}^P|\,dt,
 \qquad d\langle M^{P,i}\rangle_t=(S_t^i)^2(a_t^P)_{ii}\,dt.
\end{align*}
Observe that $d\operatorname{Var}(V^{P,i})+d\langle M^{P,i}\rangle$ is absolutely continuous with respect to $dt$ for every $P\in\mathcal P_\Theta$ and $i=1,\ldots,d$. By \cite[Theorem~2.2]{nutz2012pathwise}, for every $T>0$, there exists a continuous $\mathcal P_\Theta$-aggregator $I^T$ on $[0,T]$ such that
\begin{align}
 I_t^T=I_t^P
 \quad\text{for all }0\le t\le T,\quad P\text{-a.s.},
 \qquad P\in\mathcal P_\Theta.
\end{align}
Observe that, for $0<T\le S$,
\[
 I_t^T=I_t^P=I_t^S
 \quad\text{for all }0\le t\le T,\quad P\text{-a.s.},
 \qquad P\in\mathcal P_\Theta.
\]
Define
\begin{align*}
 I_t:=I_t^n,\qquad n-1\le t<n,\quad n\in\mathbb N.
\end{align*}
The process $I$ is $\mathbb G$-progressively measurable and satisfies
\begin{align*}
 I_t=I_t^P
 \quad\text{for all }t\ge0,\quad P\text{-a.s.},
 \qquad P\in\mathcal P_\Theta.
\end{align*}
Since each $I^P$ is continuous, $I$ is a continuous $\mathcal P_\Theta$-aggregator satisfying \eqref{eqn:2-13}.
This completes the proof.

\end{proof}

The following assumption provides an alternative to Assumption~\ref{ass:CH} for constructing the aggregator.

\begin{assume}\label{ass:cadlag}
For every $P\in\mathcal P_\Theta$, the volatility process $\sigma^P$ has a c\`adl\`ag version.
\end{assume}
When Assumption~\ref{ass:cadlag} is imposed, $\mathcal P_\Theta$
denotes the subclass of laws in Definition~2.1 whose volatility
process admits a c\`adl\`ag version. 

\begin{lemma}\label{lemma:aggre_cadlag}
Suppose Assumptions~\ref{ass:uncertainty} and~\ref{ass:cadlag} hold. Then there exists a continuous $\mathcal P_\Theta$-aggregator $I$ such that, for every $P\in\mathcal P_\Theta$,
\begin{align}\label{eqn:2-15}
 I_t=\sum_{i=1}^d\int_0^t\frac{q_s^i}{S_s^i}\,dS_s^i
       -r\int_0^t q_s^\top\mathbf1_d\,ds,
 \qquad t\ge0,\quad P\text{-a.s.}
\end{align}

\end{lemma}

\begin{proof}
We first construct a c\`adl\`ag $\mathcal P_\Theta$-aggregator
$\widetilde a$ of $\{a^P:P\in\mathcal P_\Theta\}$.
Under Assumption~\ref{ass:cadlag}, we take $\sigma^P$ to have c\`adl\`ag paths for every $P\in\mathcal P_\Theta$. Since $\mathcal C$ is closed, $a_t^P\in\mathcal C$ for every $t\ge0$, $P$-almost surely.
Lemma~\ref{lemma:aggregator} gives a $\mathbb G$-predictable process $\widehat a$ satisfying $\widehat a=a^P$, $dt\otimes P$-almost everywhere, for every $P\in\mathcal P_\Theta$. Define
\begin{align*}
 \widetilde a_t:=
 \begin{cases}
 \displaystyle\lim_{n\to\infty}n\bigl(A_{t+\frac{1}{n}}-A_t\bigr),
 &\text{if the limit exists and belongs to }\mathcal C,\\
 a^*,&\text{otherwise},
 \end{cases}
\end{align*}
where $A_t:=\int_0^t\widehat a_s\,ds$.
Since $\mathbb G$ is a right-continuous filtration, $\widetilde a_t$ is $\mathcal G_t$-measurable for every $t\ge0$.
For each $P\in\mathcal P_\Theta$, there exists a set $E^P\in\mathcal F^P$ with $P(E^P)=1$ such that, for every $\omega\in E^P$, the path $a_\cdot^P(\omega)$ is c\`adl\`ag, takes values in $\mathcal C$, and satisfies
\begin{align*}
 A_t(\omega)=\int_0^t a_s^P(\omega)\,ds
 \qquad\text{for every }t\ge0.
\end{align*}
For $\omega\in E^P$ and $t\ge0$, right continuity gives
\begin{align}
 \lim_{n\to\infty}
 \left|n\bigl(A_{t+\frac{1}{n}}(\omega)-A_t(\omega)\bigr)-a_t^P(\omega)\right|
 &=\lim_{n\to\infty}
 \left|n\int_t^{t+\frac{1}{n}}
       \bigl(a_s^P(\omega)-a_t^P(\omega)\bigr)\,ds\right|\\
 &\le\lim_{n\to\infty}
 \sup_{t\le s\le t+\frac{1}{n}}
       |a_s^P(\omega)-a_t^P(\omega)|=0.\label{eqn:a-2}
\end{align}
Since $a_t^P(\omega)\in\mathcal C$, \eqref{eqn:a-2} and the definition of $\widetilde a$ give
\begin{align*}
 |\widetilde a_t(\omega)-a_t^P(\omega)|
 &=\lim_{n\to\infty}
 \left|n\bigl(A_{t+\frac{1}{n}}(\omega)-A_t(\omega)\bigr)-a_t^P(\omega)\right|
 =0,
 \qquad t\ge0,\quad \omega\in E^P.
\end{align*}
Thus $\widetilde a_\cdot(\omega)$ is c\`adl\`ag for every $\omega\in E^P$, and
\begin{align*}
 P\!\left(\left\{\omega:
 \widetilde a_\cdot(\omega)\text{ is c\`adl\`ag},\quad
 \widetilde a_t(\omega)=a_t^P(\omega)\text{ for every }t\ge0
 \right\}\right)=1,
 \qquad P\in\mathcal P_\Theta.
\end{align*}
Let $N:=\{\omega:\widetilde a_\cdot(\omega)\text{ is not c\`adl\`ag}\}$.
Since $N\subseteq(E^P)^c$ for every $P\in\mathcal P_\Theta$, we have $N\in\mathcal G_0$ and $P(N)=0$ for every $P\in\mathcal P_\Theta$.
Redefine $\widetilde a_t:=a^*$ on $N$ for all $t\ge0$. Then $\widetilde a$ is a c\`adl\`ag $\mathcal P_\Theta$-aggregator of $\{a^P:P\in\mathcal P_\Theta\}$.

 We next construct a sequence of predictable step processes. Let $Q_t:=\beta(\widetilde a_t)$. By Lemma~\ref{lemma:conti_selction}, $Q$ is bounded, $\mathbb G$-adapted, and c\`adl\`ag, and it is a $\mathcal P_\Theta$-aggregator of $\{\beta(a^P):P\in\mathcal P_\Theta\}$. For each $n\in\mathbb N$, define recursively
\begin{align*}
 \tau_0^n:=0,\qquad
 \tau_{k+1}^n:=\inf\left\{t>\tau_k^n:
             |Q_t-Q_{\tau_k^n}|>2^{-n}\right\},
 \qquad k\ge0,
\end{align*}
where $\inf\varnothing:=\infty$ and $\tau_{k+1}^n:=\infty$ whenever $\tau_k^n=\infty$.
By \cite[Proposition~3.9]{le2016brownian} and the right continuity of $\mathbb G$, the times $\tau_k^n$ are $\mathbb G$-stopping times by induction.
By the definition of $\tau_{k+1}^n$ and right continuity of $Q$, we have
\begin{align*}
 \tau_{k+1}^n>\tau_k^n,\qquad
 |Q_{\tau_{k+1}^n}-Q_{\tau_k^n}|\ge2^{-n}
 \quad\text{whenever }\tau_{k+1}^n<\infty.
\end{align*}
 Suppose that $\{k\ge0:\tau_k^n\le T\}$ is infinite for some $T>0$. Then $\tau_k^n$ increases to some $\tau^*\in(0,T]$. Since $Q$ has a left limit at $\tau^*$,
\begin{align*}
 \lim_{k\to\infty}Q_{\tau_k^n}=Q_{\tau^*-},\qquad
 0=\lim_{k\to\infty}|Q_{\tau_{k+1}^n}-Q_{\tau_k^n}|
 \ge2^{-n}>0,
\end{align*}
a contradiction. Hence $\{k\ge0:\tau_k^n\le T\}$ is finite for every $T>0$. We can therefore define the bounded $\mathbb G$-predictable step processes
\begin{align*}
 q_0^n:=Q_0,\qquad
 q_t^n:=\sum_{k=0}^\infty Q_{\tau_k^n}
             \mathbf1_{(\tau_k^n,\tau_{k+1}^n]}(t),
 \qquad t>0,
\end{align*}
where terms with $\tau_k^n=\infty$ are omitted.

We now construct a continuous $\mathcal P_\Theta$-aggregator $I$ satisfying \eqref{eqn:2-15}. 
For each $n\in\mathbb N$, define
\begin{align*}
 I_t^n:=\sum_{\substack{k\ge0:\,\tau_k^n<\infty}}\sum_{i=1}^d
 Q_{\tau_k^n}^i
 \left[
 \log\left(\frac{S_{t\wedge\tau_{k+1}^n}^i}
                 {S_{t\wedge\tau_k^n}^i}\right)
 +\frac{1}{2}\int_{t\wedge\tau_k^n}^{t\wedge\tau_{k+1}^n}
                 (\widehat a_s)_{ii}\,ds
 \right]-r\int_0^t(q_s^n)^\top\mathbf1_d\,ds,
 \qquad t\ge0.
\end{align*}
The process $I^n$ is continuous and $\mathbb G$-adapted. For every $P\in\mathcal P_\Theta$, It\^o's formula and the identity $\widehat a=a^P$, $dt\otimes P$-almost everywhere, give
\begin{align*}
 I_t^n
 &=\sum_{i=1}^d\int_0^t\frac{q_s^{n,i}}{S_s^i}\,dS_s^i
       -r\int_0^t(q_s^n)^\top\mathbf1_d\,ds\\
 &=\int_0^t(q_s^n)^\top(\mu_s^P-r\mathbf1_d)\,ds
       +\int_0^t(q_s^n)^\top\sigma_s^P\,dW_s^P,
 \qquad t\ge0,\quad P\text{-a.s.}
\end{align*}
For each $P\in\mathcal P_\Theta$, let
\begin{align*}
 I_t^P
 &:=\sum_{i=1}^d\int_0^t\frac{q_s^i}{S_s^i}\,dS_s^i
       -r\int_0^tq_s^\top\mathbf1_d\,ds\\
 &=\int_0^tq_s^\top(\mu_s^P-r\mathbf1_d)\,ds
       +\int_0^tq_s^\top\sigma_s^P\,dW_s^P.
\end{align*}
By a simple calculation, we obtain
\begin{align*}
 I_t^n-I_t^P
 &=\int_0^t(q_s^n-q_s)^\top(\mu_s^P-r\mathbf1_d)\,ds
   +\int_0^t(q_s^n-q_s)^\top\sigma_s^P\,dW_s^P.
\end{align*}
Observe that
\begin{align*}
 |q_t^n-Q_t|
 &=|Q_{\tau_k^n}-Q_t|\le2^{-n},
 \qquad \tau_k^n<t<\tau_{k+1}^n,\\
 Q_t&=\beta(a_t^P)=q_t,
 \qquad dt\otimes P\text{-almost everywhere}.
\end{align*}
Then, for every $T>0$,
\begin{align}\label{eqn:2-16}
 \begin{aligned}
 \mathbb E^P\!\left[\sup_{0\le t\le T}|I_t^n-I_t^P|^2\right]
 &\le C(T+1)\mathbb E^P\!\int_0^T|q_s^n-q_s|^2\,ds\\
 &\le C(T+1)T4^{-n},
 \end{aligned}
\end{align}
where $C>0$ is independent of $P$, $T$, and $n$. By \eqref{eqn:2-16} and Tonelli's theorem, for every $m\in\mathbb N$,
\begin{align*}
 \mathbb E^P\!\left[
 \sum_{n=1}^\infty\sup_{0\le t\le m}|I_t^n-I_t^P|^2
 \right]
 \le C(m+1)m\sum_{n=1}^\infty4^{-n}<\infty.
\end{align*}
Consequently,
\begin{align}\label{eqn:2-17}
 \lim_{n\to\infty}\sup_{0\le t\le m}|I_t^n-I_t^P|=0
 \quad\text{for every }m\in\mathbb N,\quad P\text{-a.s.}
\end{align}
Define
\begin{align*}
 I_t:=\limsup_{n\to\infty}I_t^n,\qquad t\ge0,
\end{align*}
with $I_t:=0$ whenever the limit superior is not finite. Since each $I^n$ is $\mathbb G$-progressively measurable, so is $I$. By \eqref{eqn:2-17},
\begin{align*}
 I_t=I_t^P
 \quad\text{for every }t\ge0,\quad P\text{-a.s.},
 \qquad P\in\mathcal P_\Theta.
\end{align*}
Since each $I^P$ is continuous, $I$ is a continuous $\mathcal P_\Theta$-aggregator satisfying \eqref{eqn:2-15}.
This completes the proof.
\end{proof}

Using the path functionals in Assumption~\ref{ass:upperbound}, define, for $h>0$, $z\in\mathcal C_+$, and $t\ge0$,
\begin{align*}
 H_t^z&:=g\bigl(t,h,(z_s)_{0\le s\le t}\bigr),\quad \Upsilon_t^z:=\mathfrak S\bigl(t,h,(z_s)_{0\le s\le t}\bigr),\quad c_t^z:=\mathfrak C\bigl(t,h,(z_s)_{0\le s\le t},(H_s^z)_{0\le s\le t},(\Upsilon_s^z)_{0\le s\le t}\bigr),\\
 X_t^z&:=\mathfrak X\bigl(t,h,(z_s)_{0\le s\le t},(H_s^z)_{0\le s\le t},(\Upsilon_s^z)_{0\le s\le t}\bigr),\quad 
 p_t^z:=\mathfrak P\bigl(t,h,(z_s)_{0\le s\le t},(H_s^z)_{0\le s\le t},(\Upsilon_s^z)_{0\le s\le t}\bigr).
\end{align*}
The last three expressions are defined whenever $H^z$ and $\Upsilon^z$ are c\`adl\`ag on $[0,t]$.

\begin{lemma}
\label{lemma:common-admissibility}
For $x,h>0$, suppose Assumptions~\ref{ass:uncertainty} and~\ref{ass:upperbound} hold, together with either Assumption~\ref{ass:CH} or Assumption~\ref{ass:cadlag}. Then
\begin{align}\label{eqn:2-18}
 \begin{aligned}
 (c^Y,\pi^Y,\Upsilon^Y)\in\mathcal A(x,h;\mathcal P_\Theta),\quad
 H^Y=H^{h,c^Y},\quad X^Y=X^{P,c^Y,\pi^Y,\Upsilon^Y},
 \quad P\text{-a.s.},\quad P\in\mathcal P_\Theta,
 \end{aligned}
\end{align}
where
\begin{align*}
 \pi_t^Y:=q_tp_t^Y,\qquad t\ge0,
\end{align*}
and $Y$ is defined by
\begin{align*}
 E_t&:=e^{-I_t+\frac{1}{2}(\kappa^*)^2t},\\
 V_t&:=y^*+\int_0^t E_s^{-1}f(s,E_sV_s)\,ds,\qquad Y_t:=E_tV_t.
\end{align*}
Here $y^*=y^*(x,h)$ is the minimizer in Assumption~\ref{ass:upperbound}, and $I$ is the continuous $\mathbb G$-progressively measurable $\mathcal P_\Theta$-aggregator constructed in Lemma~\ref{lemma:aggre_CH} or Lemma~\ref{lemma:aggre_cadlag}.
\end{lemma}

\begin{proof}
We first prove that $Y$ is strictly positive, continuous, and $\mathbb G$-progressively measurable.
For every $T>0$, $0\le s\le T$, and $u,v\ge0$,
\begin{align}
 |E_s^{-1}f(s,E_su)-E_s^{-1}f(s,E_sv)|\le L_T|u-v|.\label{eqn:a-3}
\end{align}
By \eqref{eqn:a-3} and the $\mathbb G$-progressive measurability of $E$, there exists a unique continuous $\mathbb G$-progressively measurable process $V$ satisfying
\begin{align*}
 V_t=y^*+\int_0^t E_s^{-1}f(s,E_sV_s)\,ds,\qquad t\ge0.
\end{align*}
One can easily check that $y^*e^{-L_Tt}\le V_t\le y^*e^{L_Tt}$ for every $T>0$ and $0\le t\le T$. Thus $Y=EV$ is strictly positive, continuous, and $\mathbb G$-progressively measurable.

 Fix $P\in\mathcal P_\Theta$ and $T>0$. We next prove that $Y$ and $Y^*$ are weak solutions on $[0,T]$ of
 \begin{align}\label{eqn:2-19}
 dZ_t=f(t,Z_t)\,dt-\kappa^*Z_t\,dB_t,\qquad Z_0=y^*.
\end{align}
By a direct calculation and Lemmas~\ref{lemma:conti_selction} and~\ref{lemma:aggregator},
\begin{align}
 dI_t&=\bigl((\kappa^*)^2+\lambda_t^P\bigr)\,dt+q_t^\top\sigma_t^P\,dW_t^P,\\
 dE_t&=-\lambda_t^PE_t\,dt-E_tq_t^\top\sigma_t^P\,dW_t^P,\\
 dY_t&=\bigl(f(t,Y_t)-\lambda_t^PY_t\bigr)\,dt-Y_tq_t^\top\sigma_t^P\,dW_t^P,
 \qquad Y_0=y^*,\label{eqn:2-20}
\end{align}
where $\lambda_t^P:=q_t^\top(\mu_t^P-r\mathbf1_d)-(\kappa^*)^2$. By Lemmas~\ref{lemma:conti_selction} and~\ref{lemma:aggregator} and compactness of $\Theta$, there exists a constant $C>0$ such that
\begin{align*}
 0\le\lambda_t^P\le C,\qquad
 \left|\frac{\lambda_t^P}{(\kappa^*)^2}(\sigma_t^P)^\top q_t\right|^2
 =\frac{(\lambda_t^P)^2}{(\kappa^*)^2}\le C,
 \qquad dt\otimes P\text{-almost everywhere}.
\end{align*}
Define $Q^{P,T}$ on $\mathcal F_T^P$ by 
 \begin{align}
 \frac{dQ^{P,T}}{dP}
 :=e^{-\int_0^T
 \left(\frac{\lambda_s^P}{(\kappa^*)^2}(\sigma_s^P)^\top q_s\right)^\top dW_s^P-\frac{1}{2}\int_0^T
 \left|\frac{\lambda_s^P}{(\kappa^*)^2}(\sigma_s^P)^\top q_s\right|^2\,ds}.\label{eqn:2-21}
 \end{align}
Girsanov's theorem implies that $Q^{P,T}$ and $P$ are equivalent and that $\widetilde W_t^{P,T}:=W_t^P+\int_0^t\frac{\lambda_s^P}{(\kappa^*)^2}(\sigma_s^P)^\top q_s\,ds$ is a Brownian motion on $[0,T]$ under $Q^{P,T}$ with respect to $\mathbb F^P$. Therefore,
\begin{align*}
 dY_t=f(t,Y_t)\,dt-Y_tq_t^\top\sigma_t^P\,d\widetilde W_t^{P,T},
 \qquad 0\le t\le T.
\end{align*}
Since $q_t^\top a_t^Pq_t=(\kappa^*)^2$, $dt\otimes P$-almost everywhere, L\'evy's characterization theorem shows that $\widetilde B_t^{P,T}:=\frac{1}{\kappa^*}\int_0^t q_s^\top\sigma_s^P\,d\widetilde W_s^{P,T}$ is a one-dimensional Brownian motion under $Q^{P,T}$. Hence
\begin{align}\label{eqn:a-6}
 dY_t=f(t,Y_t)\,dt-\kappa^*Y_t\,d\widetilde B_t^{P,T},
 \qquad 0\le t\le T.
\end{align}
Similarly,
\begin{align*}
 dY_t^*=f(t,Y_t^*)\,dt-\kappa^*Y_t^*\,dB_t^*,
\end{align*}
where $B_t^*:=\frac{1}{\kappa^*}\bigl((\sigma^*)^{-1}(\mu^*-r\mathbf1_d)\bigr)^\top W_t^{P^*}$ is a one-dimensional Brownian motion under $P^*$.

We next prove that, for every $P\in\mathcal P_\Theta$ and $T>0$, the processes $H^Y,c^Y,\Upsilon^Y,X^Y,p^Y$ have c\`adl\`ag paths on $[0,T]$, the process $K^{c^Y,\Upsilon^Y}$ has c\`adl\`ag paths of finite variation on $[0,T]$, and
\begin{align}\label{eqn:2-22}
 \begin{aligned}
 H_t^Y&=H_t^{h,c^Y},\quad c_t^Y\ge0,\quad c_t^Y\ge\ell(H_t^Y),\\
 X_t^Y&\ge b\bigl(t,(c_s^Y)_{0\le s\le t},(H_s^Y)_{0\le s\le t},(\Upsilon_s^Y)_{0\le s\le t}\bigr),\quad
 X_0^Y=x+K_0^{c^Y,\Upsilon^Y},
 \qquad 0\le t\le T,\quad P\text{-a.s.}
 \end{aligned}
\end{align}
We also prove that $\int_0^T(c_t^Y+|\pi_t^Y|^2)\,dt<\infty$, $P$-almost surely. By Assumption~\ref{ass:upperbound} and Lemma~\ref{lemma:conti_selction}, $\pi_t^*=\beta(a^*)p_t^{Y^*}$ and $|\beta(a^*)|>0$. By the definition of $\mathcal A(x,h;\{P^*\})$, we have
\begin{align*}
 \int_0^T\bigl(c_t^{Y^*}+|p_t^{Y^*}|^2\bigr)\,dt
 =\int_0^T\left(c_t^{Y^*}+\frac{|\pi_t^*|^2}{|\beta(a^*)|^2}\right)dt
 <\infty,\qquad P^*\text{-a.s.}
\end{align*}
By Assumption~\ref{ass:upperbound}, there exists $\Omega^*\in\mathcal F^{P^*}$ with $P^*(\Omega^*)=1$ on which the stated path regularity, \eqref{eqn:2-22}, and this integrability property hold with $Y$ and $P$ replaced by $Y^*$ and $P^*$, respectively, and $Y^*$ is strictly positive and continuous. Using strictly positive continuous versions of $Y$ and $Y^*$, define the path maps $\bar\Phi_T^Y,\bar\Phi_T^{Y^*}:\Omega\to C([0,T];(0,\infty))$ by
\begin{align*}
 \bar\Phi_T^Y(\omega):=(Y_t(\omega))_{0\le t\le T},\qquad
 \bar\Phi_T^{Y^*}(\omega):=(Y_t^*(\omega))_{0\le t\le T}.
\end{align*}
These maps are $\mathcal F_T^P$-measurable and $\mathcal F_T^{P^*}$-measurable, respectively. 
Since $C([0,T];(0,\infty))$ is Polish, it follows from \cite[Lemma~1.25]{kallenberg1997foundations} that there exist $\mathcal F_T$-measurable maps
\begin{align*}
 \Phi_T^Y,\Phi_T^{Y^*}:\Omega\longrightarrow C([0,T];(0,\infty))
\end{align*}
such that
\begin{align*}
 \Phi_T^Y=\bar\Phi_T^Y,\qquad Q^{P,T}\text{-a.s.},\qquad 
 \Phi_T^{Y^*}=\bar\Phi_T^{Y^*},\qquad P^*\text{-a.s.}
\end{align*}
By [Problem~1.4.3]\cite{zhang2017backward}, there exists a Borel set $\bar\Omega^*\in\mathcal F$ such that
\begin{align*}
 \bar\Omega^*\subset\Omega^*\cap\{\Phi_T^{Y^*}=\bar\Phi_T^{Y^*}\},
 \qquad P^*(\bar\Omega^*)=1.
\end{align*}
The path maps induce probability measures
\begin{align*}
 Q^{P,T}\circ(\Phi_T^Y)^{-1},\qquad
 P^*\circ(\Phi_T^{Y^*})^{-1}
\end{align*}
on $\mathcal B(C([0,T];(0,\infty)))$. By Assumption~\ref{ass:upperbound} and \cite[Theorems~26.8 and~26.18]{klenke2020probability}, uniqueness in law holds for \eqref{eqn:2-19}. Since $Y$ under $Q^{P,T}$ and $Y^*$ under $P^*$ are weak solutions of this SDE with initial value $y^*$, we have
\begin{align}\label{eqn:2-23}
 Q^{P,T}\circ(\Phi_T^Y)^{-1}(A)
 =P^*\circ(\Phi_T^{Y^*})^{-1}(A),
 \qquad A\in\mathcal B(C([0,T];(0,\infty))).
\end{align}
Since $\Phi_T^{Y^*}$ is Borel measurable and $\bar\Omega^*$ is Borel, \cite[Definitions~10.4 and~10.5, Proposition~13.2(6), and Corollary~15.10]{tserunyan2016introduction} imply that
\begin{align*}
 \Phi_T^{Y^*}(\bar\Omega^*)
 \in\mathcal B(C([0,T];(0,\infty)))^{P^*\circ(\Phi_T^{Y^*})^{-1}}\,.
\end{align*}
Here the superscript indicates completion of $\mathcal B(C([0,T];(0,\infty)))$ with respect to $P^*\circ(\Phi_T^{Y^*})^{-1}$.
Since $P^*(\bar\Omega^*)=1$, we have
\begin{align*}
 \bigl(P^*\circ(\Phi_T^{Y^*})^{-1}\bigr)
 \bigl(\Phi_T^{Y^*}(\bar\Omega^*)\bigr)=1\,.
\end{align*}
By \cite[Problem~1.4.3]{zhang2017backward}, there exists $M\in\mathcal B(C([0,T];(0,\infty)))$ such that
\begin{align}\label{eqn:2-24}
 M\subset\Phi_T^{Y^*}(\bar\Omega^*),\qquad
 \bigl(P^*\circ(\Phi_T^{Y^*})^{-1}\bigr)(M)=1.
\end{align}
Thus, it follows from \eqref{eqn:2-23} that
\begin{align*}
 Q^{P,T}\bigl(\{\omega:\Phi_T^Y(\omega)\in M\}\bigr)
 =P^*\bigl(\{\omega:\Phi_T^{Y^*}(\omega)\in M\}\bigr)=1.
\end{align*}
For $\omega\in\{\Phi_T^Y\in M\}\cap\{\Phi_T^Y=\bar\Phi_T^Y\}$, \eqref{eqn:2-24} implies that there exists $\omega^*\in\bar\Omega^*$ such that
\begin{align*}
 \Phi_T^Y(\omega)=\Phi_T^{Y^*}(\omega^*).
\end{align*}
Consequently,
\begin{align}\label{eqn:2-25}
 Y_t(\omega)=Y_t^*(\omega^*),\qquad 0\le t\le T.
\end{align}
By \eqref{eqn:2-25} and nonanticipativity, $H^Y$ and $\Upsilon^Y$ have c\`adl\`ag paths on $[0,T]$.
Thus, for every $0\le t\le T$, we have
\begin{align*}
(H_t^Y,c_t^Y,\Upsilon_t^Y,X_t^Y,p_t^Y)(\omega)&=(H_t^{Y^*},c_t^{Y^*},\Upsilon_t^{Y^*},X_t^{Y^*},p_t^{Y^*})(\omega^*),\\
 K_t^{c^Y,\Upsilon^Y}(\omega)
 =&K_t^{c^{Y^*},\Upsilon^{Y^*}}(\omega^*),
\end{align*}
and
\begin{align*}
 &b\bigl(t,(c_s^Y(\omega))_{0\le s\le t},(H_s^Y(\omega))_{0\le s\le t},(\Upsilon_s^Y(\omega))_{0\le s\le t}\bigr)\\
 &\qquad=b\bigl(t,(c_s^{Y^*}(\omega^*))_{0\le s\le t},(H_s^{Y^*}(\omega^*))_{0\le s\le t},(\Upsilon_s^{Y^*}(\omega^*))_{0\le s\le t}\bigr).
\end{align*}
Since $|q|\le C$ for some constant $C>0$, these identities also give
\begin{align*}
 \int_0^T\bigl(c_t^Y(\omega)+|\pi_t^Y(\omega)|^2\bigr)\,dt
 &\le\max\{1,C^2\}\int_0^T
 \bigl(c_t^{Y^*}(\omega^*)+|p_t^{Y^*}(\omega^*)|^2\bigr)\,dt\\
 &<\infty.
\end{align*}
Thus the stated path regularity, \eqref{eqn:2-22}, and local integrability hold $Q^{P,T}$-almost surely. Since $Q^{P,T}$ and $P$ are equivalent by \eqref{eqn:2-21}, they also hold $P$-almost surely.
After modification on a set in $\mathcal G_0$ that is null under every $P\in\mathcal P_\Theta$, we take $H^Y,c^Y,\Upsilon^Y,X^Y,p^Y$ to have c\`adl\`ag paths for every $\omega\in\Omega$.

We now prove that the candidate processes are $\mathbb G$-progressively measurable. Since $Y$ is $\mathbb G$-adapted and the path functionals are jointly Borel measurable and nonanticipating, $H^Y,c^Y,\Upsilon^Y,X^Y,p^Y$ are $\mathbb G$-adapted. Since these processes are adapted and c\`adl\`ag, they are $\mathbb G$-progressively measurable. Predictability of $q$ also gives progressive measurability of $\pi^Y=qp^Y$. Moreover, $K^{c^Y,\Upsilon^Y}$ and the lower-bound process in \eqref{eqn:2-22} are $\mathbb G$-progressively measurable by the joint Borel measurability and nonanticipativity of $\mathfrak K$ and $b$.

Now we prove that $X_t^Y=X_t^{P,c^Y,\pi^Y,\Upsilon^Y}$ for every $t\ge0$, $P$-a.s. Fix $P\in\mathcal P_\Theta$ and $T>0$.
 By Assumption~\ref{ass:upperbound},
\begin{align}\label{eqn:2-26}
 \begin{aligned}
 dX_t^{Y^*}
 &=\bigl(rX_t^{Y^*}-c_t^{Y^*}+(\kappa^*)^2p_t^{Y^*}\bigr)\,dt+p_t^{Y^*}\bigl((\sigma^*)^{-1}(\mu^*-r\mathbf1_d)\bigr)^\top dW_t^{P^*}+dK_t^{c^{Y^*},\Upsilon^{Y^*}}\,,\\
    X_0^{Y^*}&=x+K_0^{c^{Y^*},\Upsilon^{Y^*}}
 \end{aligned}
\end{align}
By \eqref{eqn:a-5}, we rewrite \eqref{eqn:2-26} as
\begin{align}\label{eqn:2-27}
 \begin{aligned}
 X_t^{Y^*}
 &=x+\int_0^t\left(rX_s^{Y^*}-c_s^{Y^*}
 +\left((\kappa^*)^2+\frac{f(s,Y_s^*)}{Y_s^*}\right)p_s^{Y^*}\right)ds\\
 &\quad-\int_0^t\frac{p_s^{Y^*}}{Y_s^*}\,dY_s^*
 +K_t^{c^{Y^*},\Upsilon^{Y^*}},\qquad 0\le t\le T,\quad P^*\text{-a.s.}
 \end{aligned}
\end{align}
Since $Y^*$ is a continuous It\^o process and $p^{Y^*}$ is c\`adl\`ag, replacing $p_s^{Y^*}$ by $p_{s-}^{Y^*}$ in the stochastic integral does not change its value.
By \cite[Theorem~3]{karandikar1995pathwise} and \eqref{eqn:2-27}, there exists $\Omega_1^*\in\mathcal F^{P^*}$ with $P^*(\Omega_1^*)=1$ such that, for every $\omega^*\in\Omega_1^*$,
\begin{align*}
 X_t^{Y^*}(\omega^*)
 &=x+\int_0^t\left(rX_s^{Y^*}(\omega^*)-c_s^{Y^*}(\omega^*)
 +\left((\kappa^*)^2+\frac{f(s,Y_s^*(\omega^*))}{Y_s^*(\omega^*)}\right)p_s^{Y^*}(\omega^*)\right)ds\\
 &\quad-\int_0^t\frac{p_{s-}^{Y^*}(\omega^*)}{Y_s^*(\omega^*)}\,dY_s^*(\omega^*)
 +K_t^{c^{Y^*},\Upsilon^{Y^*}}(\omega^*),
 \qquad 0\le t\le T.
\end{align*}
Here the last integral is understood pathwise on $[0,T]$, with initial value zero.
By the same argument as in \eqref{eqn:2-25}, applied to $\bar\Omega^*\cap\Omega_1^*$, there exists $\widehat\Omega\in\mathcal F_T^P$ with $Q^{P,T}(\widehat\Omega)=1$ such that, for every $\omega\in\widehat\Omega$, there exists $\omega^*\in\bar\Omega^*\cap\Omega_1^*$ satisfying
\begin{align*}
 Y_t(\omega)=Y_t^*(\omega^*),\qquad 0\le t\le T.
\end{align*}
Thus, we have
\begin{align*}
 X_t^Y(\omega)
 &=x+\int_0^t\left(rX_s^Y(\omega)-c_s^Y(\omega)
 +\left((\kappa^*)^2+\frac{f(s,Y_s(\omega))}{Y_s(\omega)}\right)p_s^Y(\omega)\right)ds\\
 &\quad-\int_0^t\frac{p_{s-}^Y(\omega)}{Y_s(\omega)}\,dY_s(\omega)
 +K_t^{c^Y,\Upsilon^Y}(\omega),
 \qquad 0\le t\le T,\quad P\text{-a.s.}
\end{align*}
Here the last integral is understood pathwise. Using the same pathwise integration argument as for \eqref{eqn:2-27}, we obtain
\begin{align}\label{eqn:2-28}
 \begin{aligned}
 X_t^Y
 &=x+\int_0^t\left(rX_s^Y-c_s^Y
 +\left((\kappa^*)^2+\frac{f(s,Y_s)}{Y_s}\right)p_s^Y\right)ds\\
 &\quad-\int_0^t\frac{p_s^Y}{Y_s}\,dY_s
 +K_t^{c^Y,\Upsilon^Y},
 \qquad 0\le t\le T,\quad P\text{-a.s.}
 \end{aligned}
\end{align}
 Substituting \eqref{eqn:2-20} and $\pi_t^Y=q_tp_t^Y$ into \eqref{eqn:2-28}, we obtain
\begin{align*}
 dX_t^Y
 &=\bigl(rX_t^Y-c_t^Y+((\kappa^*)^2+\lambda_t^P)p_t^Y\bigr)\,dt
 +p_t^Yq_t^\top\sigma_t^P\,dW_t^P+dK_t^{c^Y,\Upsilon^Y}\\
 &=\bigl(rX_t^Y-c_t^Y+(\pi_t^Y)^\top(\mu_t^P-r\mathbf1_d)\bigr)\,dt
 +(\pi_t^Y)^\top\sigma_t^P\,dW_t^P+dK_t^{c^Y,\Upsilon^Y}.
\end{align*}
Together with $X_0^Y=x+K_0^{c^Y,\Upsilon^Y}$, uniqueness for the linear wealth equation yields
\begin{align*}
 X_t^Y=X_t^{P,c^Y,\pi^Y,\Upsilon^Y},
 \qquad 0\le t\le T,\quad P\text{-a.s.}
\end{align*}
Thus \eqref{eqn:2-18} holds. This completes the proof.

\end{proof}

For $y>0$, let $Y$ denote the process constructed above with initial value $y$. Under each $P\in\mathcal P_\Theta$, it satisfies
\begin{align}\label{eqn:2-29}
 dY_t
 &=\bigl(f(t,Y_t)-\lambda_t^PY_t\bigr)\,dt
   -Y_tq_t^\top\sigma_t^P\,dW_t^P,
 \qquad Y_0=y,
\end{align}
where $\lambda_t^P:=q_t^\top(\mu_t^P-r\mathbf1_d)-(\kappa^*)^2$.
For each $P\in\mathcal P_\Theta$, define $\overline Y^P$ as the solution of
\begin{align}\label{eqn:2-30}
 d\overline Y_t^P
 &=f(t,\overline Y_t^P)\,dt
   -\overline Y_t^Pq_t^\top\sigma_t^P\,dW_t^P,
 \qquad \overline Y_0^P=y.
\end{align}

\begin{lemma}\label{lemma:monoton}
For $y>0$, suppose Assumptions~\ref{ass:uncertainty} and~\ref{ass:upperbound} hold, together with either Assumption~\ref{ass:CH} or Assumption~\ref{ass:cadlag}. Then, for every $P\in\mathcal P_\Theta$,
\begin{align*}
 Y_t\le\overline Y_t^P
 \qquad\text{for every }t\ge0,\quad P\text{-a.s.}
\end{align*}
\end{lemma}

\begin{proof} We prove the comparison for a fixed $P\in\mathcal P_\Theta$ on $[0,T]$, where $T>0$. Recall \eqref{eqn:2-29} and \eqref{eqn:2-30}. The strictly positive process $E$ satisfies
\begin{align*}
 dE_t=-\lambda_t^PE_t\,dt-E_tq_t^\top\sigma_t^P\,dW_t^P,
 \qquad E_0=1.
\end{align*}
Applying It\^o's formula to $\frac{Y_t-\overline Y_t^P}{E_t}$,  we have
\begin{align}\label{eqn:2-31}
 \frac{Y_t-\overline Y_t^P}{E_t}
 =\int_0^t\frac{1}{E_s}
 \bigl(f(s,Y_s)-f(s,\overline Y_s^P)-\lambda_s^P\overline Y_s^P\bigr)\,ds,
 \qquad 0\le t\le T,\quad P\text{-a.s.}
\end{align}
By Lemmas~\ref{lemma:conti_selction} and~\ref{lemma:aggregator}, $\lambda^P\ge0$, $dt\otimes P$-almost everywhere. Since $\overline Y^P>0$ and the quotient in \eqref{eqn:2-31} is absolutely continuous, by Assumption~\ref{ass:upperbound}, we obatin
\begin{align*}
 \frac{(Y_t-\overline Y_t^P)^+}{E_t}
 &=\int_0^t\frac{\mathbf1_{\{Y_s>\overline Y_s^P\}}}{E_s}
 \bigl(f(s,Y_s)-f(s,\overline Y_s^P)-\lambda_s^P\overline Y_s^P\bigr)\,ds\\
 &\le L_T\int_0^t\frac{(Y_s-\overline Y_s^P)^+}{E_s}\,ds,
 \qquad 0\le t\le T,\quad P\text{-a.s.}
\end{align*}
By Gronwall's inequality, we have
\begin{align*}
 Y_t\le\overline Y_t^P
 \quad\text{for every }0\le t\le T,\quad P\text{-a.s.}
\end{align*}
This completes the proof.
\end{proof}

\begin{assume}
\label{ass:path-comparison}
For fixed $x,h>0$, let $Y$ and $\overline Y^P$ be the processes in \eqref{eqn:2-29} and \eqref{eqn:2-30}, respectively, with $Y_0=\overline Y_0^P=y^*$, where $y^*=y^*(x,h)$ is defined in Assumption~\ref{ass:upperbound}.
Suppose that, for every $P\in\mathcal P_\Theta$,
\begin{align}\label{eqn:2-32}
 \begin{aligned}
 &\mathbb E^P\!\left[
 U\bigl((c_t^Y)_{t\ge0},(H_t^Y)_{t\ge0},
        (\Upsilon_t^Y)_{t\ge0},(X_t^Y)_{t\ge0}\bigr)\right]\\
 &\qquad\ge
 \mathbb E^P\!\left[
 U\bigl((c_t^{\overline Y^P})_{t\ge0},(H_t^{\overline Y^P})_{t\ge0},
        (\Upsilon_t^{\overline Y^P})_{t\ge0},(X_t^{\overline Y^P})_{t\ge0}\bigr)\right].
 \end{aligned}
\end{align}
\end{assume}

Assumption~\ref{ass:path-comparison} is motivated by the inverse
relation between the dual state $Y$ and optimal consumption $c$
or wealth $X$. In standard dual formulations, a smaller dual
state corresponds to higher optimal consumption or wealth;
see \cite{karatzas1987optimal,cox1989optimal,karatzas1991martingale,
kramkov1999asymptotic,karatzas2003optimal,kim2026duality}.
When utility is increasing in consumption or wealth, this
relation implies that a smaller dual state leads to a higher
utility payoff. 
The ordering $Y_t\le\overline Y_t^P$ established in
Lemma~\ref{lemma:monoton} therefore provides an economic
motivation for Assumption~\ref{ass:path-comparison}.

We now state our main result.

\begin{thm}
\label{thm:weak-value}
For $x,h>0$, suppose Assumptions~\ref{ass:uncertainty},
\ref{ass:upperbound}, and~\ref{ass:path-comparison} hold,
together with either Assumption~\ref{ass:CH} or
Assumption~\ref{ass:cadlag}.
Then
\begin{align}\label{eqn:2-33}
 \begin{aligned}
 v(x,h)=v^*(x,h)
 &=\sup_{(c,\pi,\Upsilon)\in\mathcal A(x,h;\mathcal P_\Theta)}
       \inf_{P\in\mathcal P_\Theta}J(x,h;c,\pi,\Upsilon,P)\\
 &=\inf_{P\in\mathcal P_\Theta}
       \sup_{(c,\pi,\Upsilon)\in\mathcal A(x,h;\mathcal P_\Theta)}
       J(x,h;c,\pi,\Upsilon,P).
 \end{aligned}
\end{align}
Moreover, the strategy
$(c^Y,\pi^Y,\Upsilon^Y)$
$\in\mathcal A(x,h;\mathcal P_\Theta)$
constructed in Lemma~\ref{lemma:common-admissibility} satisfies
\begin{align}\label{eqn:2-34}
 \begin{aligned}
 v(x,h)
 &=\inf_{P\in\mathcal P_\Theta}J(x,h;c^Y,\pi^Y,\Upsilon^Y,P)\\
 &=J(x,h;c^Y,\pi^Y,\Upsilon^Y,P^*)
 =\mathcal J(y^*,h)+xy^*,
 \end{aligned}
\end{align}
where $y^*=y^*(x,h)$ is the minimizer in
Assumption~\ref{ass:upperbound}.
\end{thm}

\begin{proof}
We first prove that $v(x,h)\le v^*(x,h)$. Since $P^*\in\mathcal P_\Theta$ and $\mathcal A(x,h;\mathcal P_\Theta)\subset\mathcal A(x,h;\{P^*\})$, we have
\begin{align*}
 v(x,h)
 &\le\sup_{(c,\pi,\Upsilon)\in\mathcal A(x,h;\{P^*\})}
 J(x,h;c,\pi,\Upsilon,P^*)
 =v^*(x,h).
\end{align*}

We next prove the reverse inequality. Fix $P\in\mathcal P_\Theta$. By the same argument used to obtain \eqref{eqn:a-6}, \eqref{eqn:2-30} and \eqref{eqn:a-5} give
\begin{align*}
 d\overline Y_t^P
 &=f(t,\overline Y_t^P)\,dt
   -\kappa^*\overline Y_t^P\,dB_t^P,
 \qquad \overline Y_0^P=y^*,\\
 dY_t^*
 &=f(t,Y_t^*)\,dt-\kappa^*Y_t^*\,dB_t^*,
 \qquad Y_0^*=y^*,
\end{align*}
where $B^P$ and $B^*$ are one-dimensional Brownian motions under $P$ and $P^*$, respectively. Uniqueness in law therefore implies that $\overline Y^P$ under $P$ and $Y^*$ under $P^*$ have the same law on every finite time interval. Since the $\sigma$-algebra on $\mathcal C_+$ is generated by its canonical process,
\begin{align}\label{eqn:2-35}
 P\circ(\overline Y^P)^{-1}
 =P^*\circ(Y^*)^{-1}
 \qquad\text{on }\mathcal C_+.
\end{align}
As in the proof of Lemma~\ref{lemma:common-admissibility}, there exists a Borel set $\Gamma\subset\mathcal C_+$ with $P^*(Y^*\in\Gamma)=1$ such that the map $z\mapsto(c^z,H^z,\Upsilon^z,X^z)$ is Borel measurable on $\Gamma$. Since $U$ is Borel measurable, \eqref{eqn:2-35} and Assumption~\ref{ass:upperbound} imply
\begin{align}\label{eqn:2-36}
 \begin{aligned}
 &\mathbb E^P\!\left[
 U\bigl((c_t^{\overline Y^P})_{t\ge0},
        (H_t^{\overline Y^P})_{t\ge0},
        (\Upsilon_t^{\overline Y^P})_{t\ge0},
        (X_t^{\overline Y^P})_{t\ge0}\bigr)
 \right]\\
 &\quad=\mathbb E^{P^*}\!\left[
 U\bigl((c_t^{Y^*})_{t\ge0},
        (H_t^{Y^*})_{t\ge0},
        (\Upsilon_t^{Y^*})_{t\ge0},
        (X_t^{Y^*})_{t\ge0}\bigr)
 \right]
 =v^*(x,h)\in\mathbb R.
 \end{aligned}
\end{align}
Thus by \eqref{eqn:2-32}, \eqref{eqn:2-36} and Lemma~\ref{lemma:common-admissibility}, we obtain
\begin{align}\label{eqn:2-37}
 J(x,h;c^Y,\pi^Y,\Upsilon^Y,P)\ge v^*(x,h),
 \qquad P\in\mathcal P_\Theta.
\end{align}
By the definition of $v(x,h)$,
\begin{align*}
 v(x,h)
 \ge\inf_{P\in\mathcal P_\Theta}
 J(x,h;c^Y,\pi^Y,\Upsilon^Y,P)
 \ge v^*(x,h).
\end{align*}
Together with the upper bound, this gives $v(x,h)=v^*(x,h)$. Moreover, \eqref{eqn:2-37} and admissibility under $P^*$ yield
\begin{align*}
 v^*(x,h)
 \le J(x,h;c^Y,\pi^Y,\Upsilon^Y,P^*)
 \le v^*(x,h).
\end{align*}
Thus \eqref{eqn:2-34} holds.

We finally prove  \eqref{eqn:2-33}. For $P^*\in\mathcal P_\Theta$, we have
\begin{align*}
 v(x,h)
 &\le\inf_{P\in\mathcal P_\Theta}
       \sup_{(c,\pi,\Upsilon)\in\mathcal A(x,h;\mathcal P_\Theta)}
       J(x,h;c,\pi,\Upsilon,P)\\
 &\le\sup_{(c,\pi,\Upsilon)\in\mathcal A(x,h;\mathcal P_\Theta)}
       J(x,h;c,\pi,\Upsilon,P^*)\\
 &\le\sup_{(c,\pi,\Upsilon)\in\mathcal A(x,h;\{P^*\})}
       J(x,h;c,\pi,\Upsilon,P^*)
 =v^*(x,h)=v(x,h).
\end{align*}
This completes the proof.
\end{proof}

\begin{remark}\label{rmk:useful}
The admissibility conditions in the present formulation can be adapted to different models. In the proof of Lemma~\ref{lemma:common-admissibility}, \eqref{eqn:2-25} transfers pathwise conditions on consumption, habit, and additional controls from the auxiliary solution to the candidate processes under every $P\in\mathcal P_\Theta$. For example, if the auxiliary solution satisfies $c_t^*\le\bar c$ for a constant $\bar c>0$, then $c_t^Y\le\bar c$ under every $P\in\mathcal P_\Theta$. The same argument accommodates further constraints on these processes.

The c\`adl\`ag requirements on $c$ and $\Upsilon$ may also be
relaxed in specific models, with corresponding adjustments
to the nonanticipating path functionals and their domains.
Moreover, Assumption~\ref{ass:path-comparison} has a natural
economic interpretation in utility-maximization problems,
as discussed following its statement. Provided that
Assumptions~\ref{ass:upperbound} and~\ref{ass:path-comparison}
remain valid with the adjusted path spaces and functional
representations, the same method yields the robust value
function and an optimal strategy for the modified formulation.
This flexibility allows the method to accommodate a broad
class of robust stochastic control problems with different
objectives, control specifications, and admissibility requirements.
\end{remark}

\section{Application}\label{sec:app}
In this section, we apply Theorem~\ref{thm:weak-value} to obtain explicit solutions to robust optimization problems.

\subsection{Robust Shortfall Aversion}

\cite{guasoni2020shortfall} introduced shortfall
aversion in a consumption and investment problem in which utility
depends on both current consumption and the habit process $H$. Raising consumption to a new peak therefore raises the
benchmark against which future consumption is evaluated. \cite{deng2022optimal} and \cite{li2024optimal}  apply exponential
and S-shaped utility, respectively, to the difference between current
consumption and a fraction of $H_t$.

We study optimal consumption and investment under shortfall aversion
when both the drift and the volatility of the risky asset are uncertain.
We take $d=1$, $r>0$, and $\rho\ge0$, and use the preference functions
$u,D,L$ of \cite{kim2026duality}. Their duality
results give the solution to the auxiliary problem under $P^*$.
Applying Theorem~\ref{thm:weak-value}, we show that the robust value
equals the value of this auxiliary problem and construct a robust
optimal strategy, both with and without discounting.

In this application, $K^{c,\Upsilon}\equiv0$ and the wealth lower bound is zero; the additional control is fixed at $\Upsilon\equiv0$ and suppressed in the notation. Let $\ell(a)=\frac{L(a)}{D(a)}$ and define
\begin{align}\label{eqn:2-38}
 U^K(c,H,X):=\int_0^\infty e^{-\rho t}u\bigl(D(H_t)c_t-L(H_t)\bigr)\,dt.
\end{align}
We use $u(0):=\lim_{z\downarrow0}u(z)$ and set the integrand in
\eqref{eqn:2-38} equal to zero whenever $H_t\le0$ or whenever
$H_t>0$ and $c_t<\ell(H_t)$.
For $x,h>0$, define
\begin{align*}
 v^K(x,h)
 &:=\sup_{(c,\pi)\in\mathcal A(x,h;\mathcal P_\Theta)}
       \inf_{P\in\mathcal P_\Theta}J^K(x,h;c,\pi,P),\\
 J^K(x,h;c,\pi,P)
 &:=\mathbb E^P\!\left[
 U^K\bigl(c,H^{h,c},X^{P,c,\pi}\bigr)\right],\\
 (v^K)^*(x,h)
 &:=\sup_{(c,\pi)\in\mathcal A(x,h;\{P^*\})}
       J^K(x,h;c,\pi,P^*).
\end{align*}

\begin{lemma}
\label{lemma:application-shortfall-upperbound}
Suppose that $u,D,L$ and $r,\rho,\mu^*,\sigma^*$ satisfy
the assumptions in \cite{kim2026duality}.
Then Assumption~\ref{ass:upperbound} holds for every
$h>0$ and $x>\frac{\ell(h)}{r}$.
More precisely, there exist functions
$z_\rho:(0,\infty)\to(0,\infty)$ and
$\bar u:(0,\infty)^2\to\mathbb R$ such that
\begin{align}\label{eqn:2-40}
 \begin{aligned}
 H_t^*&:=z_\rho^{-1}\left(z_\rho(h)\wedge
             \inf_{0\le s\le t}Y_s^*\right),
 &c_t^*&:=-\bar u_y(Y_t^*,H_t^*),\\
 \pi_t^*&:=\frac{\mu^*-r}{(\sigma^*)^2}
          Y_t^*\mathcal J_{yy}^K(Y_t^*,H_t^*),
 &X_t^{P^*,c^*,\pi^*}&=-\mathcal J_y^K(Y_t^*,H_t^*).
 \end{aligned}
\end{align}
Here
\begin{align}\label{eqn:2-39}
 \mathcal J^K(y,h):=\sup_{z>\ell(h)/r}
       \bigl\{(v^K)^*(z,h)-zy\bigr\},
 \qquad y,h>0,
\end{align}
$y^*>0$ is the unique solution of
$x=-\mathcal J_y^K(y^*,h)$, and $Y^*$ solves
\begin{align}\label{eqn:2-41}
 dY_t^*=(\rho-r)Y_t^*\,dt
 -\frac{\mu^*-r}{\sigma^*}Y_t^*\,dW_t^{P^*},
 \qquad Y_0^*=y^*.
\end{align}
\end{lemma}

\begin{proof}
We first verify the regularity of the functions in
 \eqref{eqn:2-40} and \eqref{eqn:2-39}.
By \cite[Theorems~3.5, 4.4, and~4.6; Propositions~4.2 and~A.5]{kim2026duality},
$\mathcal J^K$ is finite, $\mathcal J_y^K$ and
$\mathcal J_{yy}^K$ are continuous on $(0,\infty)^2$.
By \cite[Proposition~3.2 and Lemma~4.1]{kim2026duality},
$z_\rho$ is continuous and strictly decreasing, with
$\lim_{a\to\infty}z_\rho(a)=0$.
Thus $z_\rho^{-1}$ is well defined and continuous on
$(0,z_\rho(h)]$ for every $h>0$. By \cite[Lemmas~A.6 and~4.5]{kim2026duality} and
the strict convexity of $\mathcal J^K(\cdot,h)$,
the equation $x=-\mathcal J_y^K(y^*,h)$ has a unique
solution $y^*>0$ for every $h>0$ and
$x>\frac{\ell(h)}{r}$.
Define
\begin{align*}
 \bar u(y,h)
 :=\sup_{\ell(h)\le c\le h}
 \bigl\{u(D(h)c-L(h))-yc\bigr\}.
\end{align*}
By \cite[Proposition~2.2]{kim2026duality},
$\bar u_y$ is continuous.

We next prove that Assumption~\ref{ass:upperbound} holds.
Define $e:[0,\infty)\times\mathcal D\to\mathbb R$ by
\begin{align*}
 e(t,\eta):=\eta_t.
\end{align*}
By \cite[Lemma~13]{perkkioe2025convex}, applied on each $[0,T]$, $e$ is jointly
Borel measurable. 
Thus the functional $U^K$ defined by \eqref{eqn:2-38}
is Borel measurable.
Moreover, $(t,z)\mapsto z_t$ and
$(t,z)\mapsto\inf_{0\le s\le t}z_s$ are jointly
continuous on $[0,\infty)\times\mathcal C_+$.
Consequently, the functions
\begin{align*}
 g(t,h,z)
 &:=z_\rho^{-1}\left(
 z_\rho(h)\wedge\inf_{0\le s\le t}z_s\right),\quad \mathfrak C(t,h,z,\eta,\xi)
 :=-\bar u_y\bigl(z_t,g(t,h,z)\bigr),\\ \mathfrak X(t,h,z,\eta,\xi)
 &:=-\mathcal J_y^K\bigl(z_t,g(t,h,z)\bigr), \quad 
 \mathfrak P(t,h,z,\eta,\xi)
 :=z_t\mathcal J_{yy}^K\bigl(z_t,g(t,h,z)\bigr),
 \qquad \mathfrak S\equiv0,
\end{align*}
are jointly Borel measurable and nonanticipating.
Since $Y^*$ is $\mathbb G$-progressively measurable,
\eqref{eqn:2-40} and \eqref{eqn:2-41}, together with \cite[Lemmas~3.4 and~4.3; Theorems~3.5 and~4.6]{kim2026duality}, imply that
Assumption~\ref{ass:upperbound} holds.
This completes the proof.
\end{proof}

\begin{thm}
\label{thm:application-shortfall}
Suppose Assumption~\ref{ass:uncertainty} and the hypotheses of Lemma~\ref{lemma:application-shortfall-upperbound} hold, together with either Assumption~\ref{ass:CH} or Assumption~\ref{ass:cadlag}. Then, for $h>0$ and $x>\frac{\ell(h)}{r}$,
\begin{align}\label{eqn:2-42}
 \begin{aligned}
 v^K(x,h)=(v^K)^*(x,h)
 =\min_{y>0}\{\mathcal J^K(y,h)+xy\}=\mathcal J^K(y^*,h)+xy^*,
 \end{aligned}
\end{align}
where $\mathcal J^K$ is defined by \eqref{eqn:2-39} and $y^*>0$ is the unique solution of $-\mathcal J_y^K(y^*,h)=x$. Moreover, the strategy $(c^Y,\pi^Y)\in\mathcal A(x,h;\mathcal P_\Theta)$ is optimal for the robust problem and satisfies
\begin{align}\label{eqn:2-43}
 v^K(x,h)
 =\inf_{P\in\mathcal P_\Theta}J^K(x,h;c^Y,\pi^Y,P)
 =J^K(x,h;c^Y,\pi^Y,P^*),
\end{align}
where
\begin{align}\label{eqn:2-44}
 c_t^Y:=-\bar u_y(Y_t,H_t^Y),\qquad
 \pi_t^Y:=q_tY_t\mathcal J_{yy}^K(Y_t,H_t^Y),
 \qquad t\ge0.
\end{align}
Here $z_\rho$ and $\bar u$ are the functions in Lemma~\ref{lemma:application-shortfall-upperbound}, $Y$ is the process in Lemma~\ref{lemma:common-admissibility} with $f(t,y)=(\rho-r)y$ and $Y_0=y^*$, and $q_t=\beta(\widehat a_t)$.
\end{thm}

\begin{proof}
Fix $P\in\mathcal P_\Theta$. By \eqref{eqn:2-29} and \eqref{eqn:2-30},
\begin{align*}
 dY_t
 &=(\rho-r-\lambda_t^P)Y_t\,dt-Y_tq_t\sigma_t^P\,dW_t^P,\\
 d\overline Y_t^P
 &=(\rho-r)\overline Y_t^P\,dt
   -\overline Y_t^Pq_t\sigma_t^P\,dW_t^P,
 \qquad Y_0=\overline Y_0^P=y^*,
\end{align*}
where $\lambda_t^P=q_t(\mu_t^P-r)-(\kappa^*)^2$. Lemmas~\ref{lemma:conti_selction} and~\ref{lemma:aggregator} give $\lambda_t^P\ge0$, $dt\otimes P$-almost everywhere. Thus we have \begin{align}\label{eqn:2-45}
 e^{-\int_0^t\lambda_u^P\,du}\overline Y_s^P
 \le e^{-\int_0^s\lambda_u^P\,du}\overline Y_s^P
 =Y_s\le\overline Y_s^P,
 \qquad 0\le s\le t,\quad P\text{-a.s.}
\end{align}

We next prove that $\frac{Y_t}{D(H_t^Y)}\le\frac{\overline Y_t^P}{D(H_t^{\overline Y^P})}$. First, we show that $\frac{z_\rho(h)}{D(h)}$ is positive and nonincreasing.
By \cite[Proposition~3.2; Lemmas~4.1, A.1, and~B.1; Assumption~2.1]{kim2026duality}, the functions
\begin{align*}
 &\frac{z_\rho(h)}{(D(h)h-L(h))'u'(D(h)h-L(h))},\\
 &\frac{(D(h)h-L(h))'}{D(h)}
 =1-\ell'(h)+\frac{D'(h)}{D(h)}(h-\ell(h)),\\
 &u'(D(h)h-L(h)),\qquad h>0,
\end{align*}
are positive and nonincreasing. Since
\begin{align*}
 \frac{z_\rho(h)}{D(h)}
 &=\frac{z_\rho(h)}{(D(h)h-L(h))'u'(D(h)h-L(h))}
   \frac{(D(h)h-L(h))'}{D(h)}
   u'(D(h)h-L(h)),
\end{align*}
the function $\frac{z_\rho(h)}{D(h)}$ is also positive and nonincreasing. We now prove that $\frac{Y_t}{D(H_t^Y)}\le\frac{\overline Y_t^P}{D(H_t^{\overline Y^P})}$. By \eqref{eqn:2-45}, 
\begin{align*}
 e^{-\int_0^t\lambda_u^P\,du}
 \inf_{0\le s\le t}\overline Y_s^P
 &\le\inf_{0\le s\le t}Y_s
 \le\inf_{0\le s\le t}\overline Y_s^P.
\end{align*}
Since $e^{-\int_0^t\lambda_u^P\,du}\le1$, it follows that
\begin{align*}
 e^{-\int_0^t\lambda_u^P\,du}
 \left(z_\rho(h)\wedge\inf_{0\le s\le t}\overline Y_s^P\right)&=
 \left(e^{-\int_0^t\lambda_u^P\,du}z_\rho(h)\right)
 \wedge
 \left(e^{-\int_0^t\lambda_u^P\,du}
       \inf_{0\le s\le t}\overline Y_s^P\right)\\
 &\le z_\rho(h)\wedge\inf_{0\le s\le t}Y_s
 \le z_\rho(h)\wedge\inf_{0\le s\le t}\overline Y_s^P.
\end{align*}
By \eqref{eqn:2-40} and \cite[Proposition~3.2 and Lemma~4.1]{kim2026duality}, we obtain
\begin{align}\label{eqn:2-46}
 \begin{aligned}
 e^{-\int_0^t\lambda_u^P\,du}z_\rho(H_t^{\overline Y^P})
 &\le z_\rho(H_t^Y)
 \le z_\rho(H_t^{\overline Y^P}),\\
 H_t^{\overline Y^P}&\le H_t^Y.
 \end{aligned}
\end{align}
By \eqref{eqn:2-45} and \eqref{eqn:2-46},
\begin{align}\label{eqn:2-47}
 \frac{Y_t}{z_\rho(H_t^Y)}
 &\le
 \frac{e^{-\int_0^t\lambda_u^P\,du}\overline Y_t^P}
      {e^{-\int_0^t\lambda_u^P\,du}z_\rho(H_t^{\overline Y^P})}
 =\frac{\overline Y_t^P}{z_\rho(H_t^{\overline Y^P})}.
\end{align}
Combining \eqref{eqn:2-46}, \eqref{eqn:2-47}, and the monotonicity of $\frac{z_\rho(h)}{D(h)}$, we obtain
\begin{align}\label{eqn:2-48}
 \begin{aligned}
 \frac{Y_t}{D(H_t^Y)}
 &=\frac{Y_t}{z_\rho(H_t^Y)}
   \frac{z_\rho(H_t^Y)}{D(H_t^Y)}\\
 &\le
 \frac{\overline Y_t^P}{z_\rho(H_t^{\overline Y^P})}
 \frac{z_\rho(H_t^{\overline Y^P})}{D(H_t^{\overline Y^P})}
 =\frac{\overline Y_t^P}{D(H_t^{\overline Y^P})}.
 \end{aligned}
\end{align}

We now prove that, for every $P\in\mathcal P_\Theta$,
\begin{align}\label{eqn:2-49}
 D(H_t^Y)c_t^Y-L(H_t^Y)
 \ge D(H_t^{\overline Y^P})c_t^{\overline Y^P}
       -L(H_t^{\overline Y^P}).
\end{align}
By \cite[Proposition~2.2]{kim2026duality}, $-\bar u_y(y,h)$ is the unique maximizer of $\sup_{\ell(h)\le c\le h}\{u(D(h)c-L(h))-yc\}$. The change of variables $z=D(h)c-L(h)$ gives
\begin{align}\label{eqn:2-50}
 \begin{aligned}
 D(h)(-\bar u_y(y,h))-L(h)
 &=\operatorname*{arg\,max}_{0\le z\le D(h)h-L(h)}
 \left\{u(z)-\frac{y}{D(h)}z-\frac{yL(h)}{D(h)}\right\}\\
 &=\operatorname*{arg\,max}_{0\le z\le D(h)h-L(h)}
 \left\{u(z)-\frac{y}{D(h)}z\right\}.
 \end{aligned}
\end{align}
Suppose, to the contrary, that $D(H_t^Y)c_t^Y-L(H_t^Y)<D(H_t^{\overline Y^P})c_t^{\overline Y^P}-L(H_t^{\overline Y^P})$. By \cite[Assumption~2.1]{kim2026duality} and \eqref{eqn:2-46},
\begin{align}\label{eqn:2-51}
 \begin{aligned}
 0\le D(H_t^Y)c_t^Y-L(H_t^Y)
 &<D(H_t^{\overline Y^P})c_t^{\overline Y^P}-L(H_t^{\overline Y^P})\\
 &\le D(H_t^{\overline Y^P})H_t^{\overline Y^P}-L(H_t^{\overline Y^P})\\
 &\le D(H_t^Y)H_t^Y-L(H_t^Y).
 \end{aligned}
\end{align}
Since $D(H_t^{\overline Y^P})c_t^{\overline Y^P}-L(H_t^{\overline Y^P})$ is the unique maximizer in \eqref{eqn:2-50} with $(y,h)=(\overline Y_t^P,H_t^{\overline Y^P})$, it follows from \eqref{eqn:2-51} that
\begin{align*}
 &\quad u\bigl(D(H_t^{\overline Y^P})c_t^{\overline Y^P}-L(H_t^{\overline Y^P})\bigr)-\frac{\overline Y_t^P}{D(H_t^{\overline Y^P})}
       \bigl(D(H_t^{\overline Y^P})c_t^{\overline Y^P}-L(H_t^{\overline Y^P})\bigr)\\
 &>u\bigl(D(H_t^Y)c_t^Y-L(H_t^Y)\bigr)
   -\frac{\overline Y_t^P}{D(H_t^{\overline Y^P})}
       \bigl(D(H_t^Y)c_t^Y-L(H_t^Y)\bigr).
\end{align*}
By a simple calculation using \eqref{eqn:2-48} and \eqref{eqn:2-51}, we obtain
\begin{align*}
 &\quad u\bigl(D(H_t^{\overline Y^P})c_t^{\overline Y^P}-L(H_t^{\overline Y^P})\bigr)
 -u\bigl(D(H_t^Y)c_t^Y-L(H_t^Y)\bigr)\\
 &>
 \frac{\overline Y_t^P}{D(H_t^{\overline Y^P})}
 \Bigl[D(H_t^{\overline Y^P})c_t^{\overline Y^P}-L(H_t^{\overline Y^P})
       -\bigl(D(H_t^Y)c_t^Y-L(H_t^Y)\bigr)\Bigr]\\
 &\ge
 \frac{Y_t}{D(H_t^Y)}
 \Bigl[D(H_t^{\overline Y^P})c_t^{\overline Y^P}-L(H_t^{\overline Y^P})
       -\bigl(D(H_t^Y)c_t^Y-L(H_t^Y)\bigr)\Bigr].
\end{align*}
Consequently,
\begin{align*}
 &\quad u\bigl(D(H_t^{\overline Y^P})c_t^{\overline Y^P}-L(H_t^{\overline Y^P})\bigr)-\frac{Y_t}{D(H_t^Y)}
       \bigl(D(H_t^{\overline Y^P})c_t^{\overline Y^P}-L(H_t^{\overline Y^P})\bigr)\\
 &>u\bigl(D(H_t^Y)c_t^Y-L(H_t^Y)\bigr)
   -\frac{Y_t}{D(H_t^Y)}\bigl(D(H_t^Y)c_t^Y-L(H_t^Y)\bigr).
\end{align*}
By \eqref{eqn:2-51}, this contradicts \eqref{eqn:2-50} with $(y,h)=(Y_t,H_t^Y)$. Thus \eqref{eqn:2-49} holds.

We finally verify Assumption~\ref{ass:path-comparison}.
Since $u$ is increasing, it follows from \eqref{eqn:2-49} that for any $P\in \mathcal{P}_{\Theta}$
\begin{align*}
 U^K(c^Y,H^Y,X^Y)
 &=\int_0^\infty e^{-\rho t}
 u\bigl(D(H_t^Y)c_t^Y-L(H_t^Y)\bigr)\,dt\\
 &\ge\int_0^\infty e^{-\rho t}
 u\bigl(D(H_t^{\overline Y^P})c_t^{\overline Y^P}
        -L(H_t^{\overline Y^P})\bigr)\,dt\\
 &=U^K(c^{\overline Y^P},H^{\overline Y^P},X^{\overline Y^P}),
 \qquad P\text{-a.s.}
\end{align*}
Assumption~\ref{ass:path-comparison} follows by taking expectations under $P$ on both sides.
Lemma~\ref{lemma:application-shortfall-upperbound} and Theorem~\ref{thm:weak-value} therefore give \eqref{eqn:2-42} and \eqref{eqn:2-43} for the strategy in \eqref{eqn:2-44}.
This completes the proof.
\end{proof}
\section{Conclusion}\label{sec:conclusion}

We have developed a unified framework for robust stochastic optimization in diffusion markets with nondominated model uncertainty. Under suitable conditions, we characterize the robust value and identify a saddle point consisting of an optimal strategy and a worst-case law. The same construction extends beyond the particular admissible class considered here to accommodate different objectives, control structures, and suitable pathwise constraints. The application to shortfall aversion demonstrates the applicability of the framework to path-dependent consumption and investment problems, both with and without discounting.

\bibliographystyle{apalike}
\bibliography{references}
\end{document}